\documentclass[a4paper,11pt]{article}
\pdfoutput=1 

\usepackage{jcappub} 

\usepackage[T1]{fontenc} 
\usepackage{xcolor}
\usepackage{subcaption}

\newcommand{\OIII}{O{\sc~iii}}

\title{\boldmath Anisotropy of the Galaxy/Lyman-$\alpha$ Forest Cross-Correlation Near the End of Reionization}

\author[a,1]{Matthew Lugatiman,\note{Corresponding author.}}
\author[a]{Anson D'Aloisio,}
\author[b,c,d]{Christopher Cain,}
\author[a]{Garett Lopez,}
\author[e]{Yongda Zhu,}
\author[a]{George D. Becker}

\affiliation[a]{Department of Physics \& Astronomy, University of California, Riverside, CA 92521, USA}
\affiliation[b]{Institute of Astronomy, University of Cambridge, Madingley Road, Cambridge CB3 0HA, UK}
\affiliation[c]{KICC - Kavli Institute for Cosmology Cambridge,
Madingley Road, CB3 0HA Cambridge, United Kingdom}
\affiliation[d]{School of Earth and Space Exploration, Arizona State University, Tempe, AZ 85287, USA}
\affiliation[e]{Steward Observatory, University of Arizona, 933 North Cherry Avenue, Tucson, AZ 85721, USA}
\emailAdd{mluga002@ucr.edu}
\emailAdd{ansond@ucr.edu}
\emailAdd{clcain3@asu.edu}
\emailAdd{garett.lopez@email.ucr.edu}
\emailAdd{yongdaz@arizona.edu}
\emailAdd{george.becker@ucr.edu}

\abstract{JWST's ability to map high-$z$ galaxies, combined with ground-based quasar spectroscopy, has opened a new window into the connection between reionization-era galaxies and their intergalactic environments. Recently, Zhu et al. (2026) reported the first measurement of the galaxy/Ly$\alpha$ forest two-dimensional cross-correlation function (2D CCF) based on a JWST survey around two of the most transmissive $z\sim5.7$ forest sightlines known to date.  Their 2D CCF exhibits an elongated feature of enhanced transmission at transverse separation of $\Delta r \approx 0.8$ times the mean free path of ionizing photons. Their preliminary analysis suggested that this feature could be in tension with current reionization models, and possible evidence for anisotropic ionizing photon escape from galaxies in a line-of-sight filament offset from the quasar. We examine this interpretation in detail using radiative transfer simulations of reionization, including a scenario where ionizing radiation escapes from galaxies only in directions perpendicular to filaments. In mock surveys with galaxy counts and mean forest transmissions similar to those in Zhu et al. (2026), we find that the 2D CCF is broadly insensitive to the clustering of ionizing sources as well as their anisotropy. We argue that the feature instead reflects a combination of sightline selection, galaxy binning, and noise from low sightline and galaxy counts.  In our fiducial model, we find features qualitatively similar to the one reported by Zhu et al. (2026) in 24\% of our mock 2D CCFs, making them substantially less rare than initially suggested. Our results highlight
the importance of detailed forward-modeling when interpreting the galaxy/Ly$\alpha$ forest CCF.}


\begin{document}
\maketitle
\raggedbottom

\section{Introduction}
\label{sec:intro}

The Epoch of Reionization marks the period when galaxy formation began to shape the physical state of the intergalactic medium (IGM). Measurements of the cosmic microwave background (CMB) large-scale polarization yield constraints on the Thomson scattering optical depth of $\tau_{\rm es}=0.0576\pm 0.0060$ \cite{Ilic2025-xj}, which can be translated to a constraint on reionization's midpoint for a given model of the ionization history.  Over the past decade, the study of high-$z$ quasar absorption spectra has sharpened our understanding of reionization's tail end at $z\approx 5-6$ \cite[e.g.][]{Fan2006, Becker2015, Eilers2018, Becker2018, Yang2020b, Becker2021, Zhu2022, Zhu2023, Zhu2021, Zhu2024, Spina2024}.   Joint analyses with CMB data can in principle yield significantly tighter constraints on the reionization history's redshift dependence \cite{2025PASA...42...49Q, 2025arXiv250515899C, 2026arXiv261028765L}. Meanwhile, the James Webb Space Telescope (JWST) is expanding our census of reionization-era galaxies and giving us a more detailed view of the physical conditions inside of them \cite[e.g.][]{2022A&A...665L...4S, 2023A&A...677A.115C,
2023ApJ...950...67M, 2023A&A...678A.173V, Endsley2023,
Pahl2024, 2024MNRAS.527.6139S, 2024MNRAS.535.2998S,
Papovich2025, Jaskot2024a, Jaskot2024b}.  In spite of these significant advances, reionization's overall timeline, its morphology, and many details concerning its connection to the high-$z$ galaxy population remain highly uncertain. 

Since 2018, galaxy surveys around high-$z$ quasar sightlines have yielded key insights into reionization, as well as our first glimpses into how galaxies 
and their environments shaped each other during the reionization epoch \cite{Davies2018b, Becker2018, Kashino2019, 2020MNRAS.494.1560M, Christenson2021, kashino2025eigerviievolvingrelationship, kakiichi2025jwstaspiredidgalaxies}.  Early work on this front was focused on mapping the environment of the $150$ cMpc-long Ly$\alpha$ trough in the spectrum of quasar ULAS J0148+0600 (J0148 hereafter), primarily with Ly$\alpha$ emitting galaxies (LAEs), and interpreting the physical conditions which gave rise to the trough \cite{Becker2018, Kashino2019, Christenson2021}. These observations produced some of the earliest evidence in support of ``late reionization'' models in which the tail end of reionization extends below $z=6$ \cite{Kulkarni2019, Keating2019, Nasir2020}.  In these models, cosmological voids at $z=5-6$ contain large-scale neutral islands that have yet to be reionized. Subsequent LAE surveys mapped the environments of two of the most transmissive $z\approx 5.7$ forest sightlines, SDSS J1306+0356 (hereafter J1306) and PSOJ359--06 (hereafter J359) \cite{Christenson2023}.  Interestingly, these maps are qualitatively similar to that of J0148; they exhibit under-densities in the galaxy distribution for impact parameters $\lesssim 10~h^{-1}$cMpc around the forest sightlines.  These maps can also be understood within the context of late reionization models.  High forest transmission in sightlines that intersect deep galaxy under-densities may be indicative of hot, recently reionized gas in the voids \cite{Gangolli2024}.

\begin{figure}[t]
    \centering
    \includegraphics[width=1.0\textwidth]{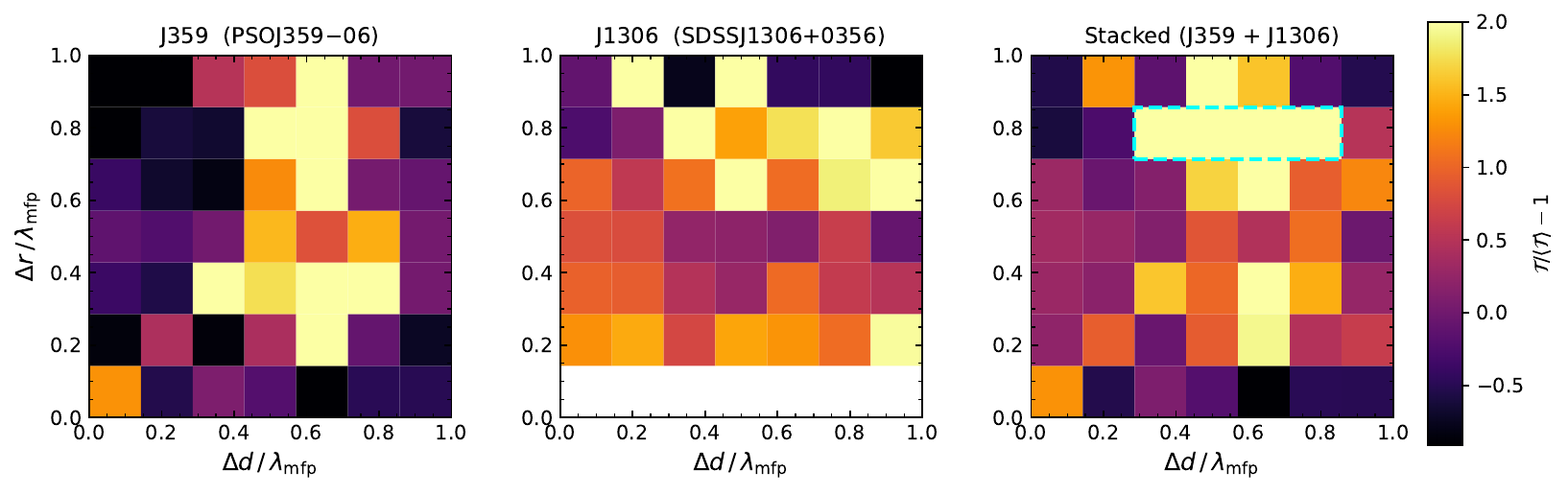}
    \caption{The right panel shows the galaxy/Ly$\alpha$ forest 2D CCF measurement of \cite{zhu2025galaxyunderdensitieshostclearest}, based on [O \textsc{iii}] emitter surveys spanning $z\approx 5.3-5.9$ around two of the most transmissive Ly$\alpha$ forest sightlines known. For illustrative purposes, the left and middle panels show the 2D CCFs for the individual sightlines that constitute the measurement. The 2D CCFs are functions of the transverse ($\Delta r$) and line-of-sight ($\Delta d$) galaxy-forest separations, in units of the mean free path of ionizing photons, $\lambda_\mathrm{mfp}$, measured by \cite{Zhu2023}. The cyan-dashed rectangle in the right panel identifies a strip of enhanced transmission in the 2D CCF at fixed $\Delta r/\lambda_{\rm mfp}$. The nature of this feature is a main focus of the current paper.}
    \label{fig:2dccf_observed}
\end{figure}

JWST has revolutionized this field owing to its ability to map reionization-era galaxies with their rest-frame optical emission lines, which are not subject to the IGM attenuation that Ly$\alpha$ suffers.   In particular, NIRCam wide-field slit-less spectroscopy (WFSS) is very effective at detecting the [O~\textsc{iii}] emission lines of $5.3 \lesssim z \lesssim7$ galaxies.  The \textsc{EIGER} and \textsc{ASPIRE} programs have exploited this capability to map the population of [\OIII] emitters around a total of 31 quasar sightlines \citep{2023ApJ...950...66K, 2023ApJ...951L...4W}. Recently, Ref. \cite{zhu2025galaxyunderdensitieshostclearest} carried out a JWST/NIRCam WFSS program to map [\OIII] emitters near the sightlines of J359 and J1306. They confirmed the conclusion of \cite{Christenson2023} that the two fields are under-dense around their forest sightlines.  They also used the maps to perform the first measurement of the two-dimensional galaxy/forest cross-correlation function (2D CCF). The 2D CCF is an extension of the 1D CCF originally measured from ground-based surveys by Refs. \cite{2018MNRAS.479...43K, 2020MNRAS.494.1560M}, 

\begin{equation}
\bar{\delta}_{\mathcal{T}}(r) = \bar{\mathcal{T}}(r)/\langle \mathcal{T} \rangle - 1,
\label{eq:CCF}
\end{equation}
where $\mathcal{T}$ is the Ly$\alpha$ forest transmission fraction (the fraction of a quasar's flux that is not absorbed by the IGM), $r$ is the distance between a galaxy and the forest sightline, $\bar{\mathcal{T}}(r)$ is the average transmission at galaxy-forest separation $r$, and $\langle \mathcal{T} \rangle$ is averaged over the forest at the epoch of observation.  Measurements of the 1D CCF from the EIGER and ASPIRE surveys have been published \cite{kashino2025eigerviievolvingrelationship, kakiichi2025jwstaspiredidgalaxies} (see also \cite{2026arXiv260614959J}).  The 2D CCF of \cite{zhu2025galaxyunderdensitieshostclearest} expresses $\bar\delta_{\mathcal{T}}$ as a function of transverse and line-of-sight separation, $\Delta r$ and $\Delta d$, respectively, providing more spatial information on the connection between galaxies and IGM transmission. 

\begin{figure}[t]
    \centering
    \includegraphics[width=1.0\textwidth]{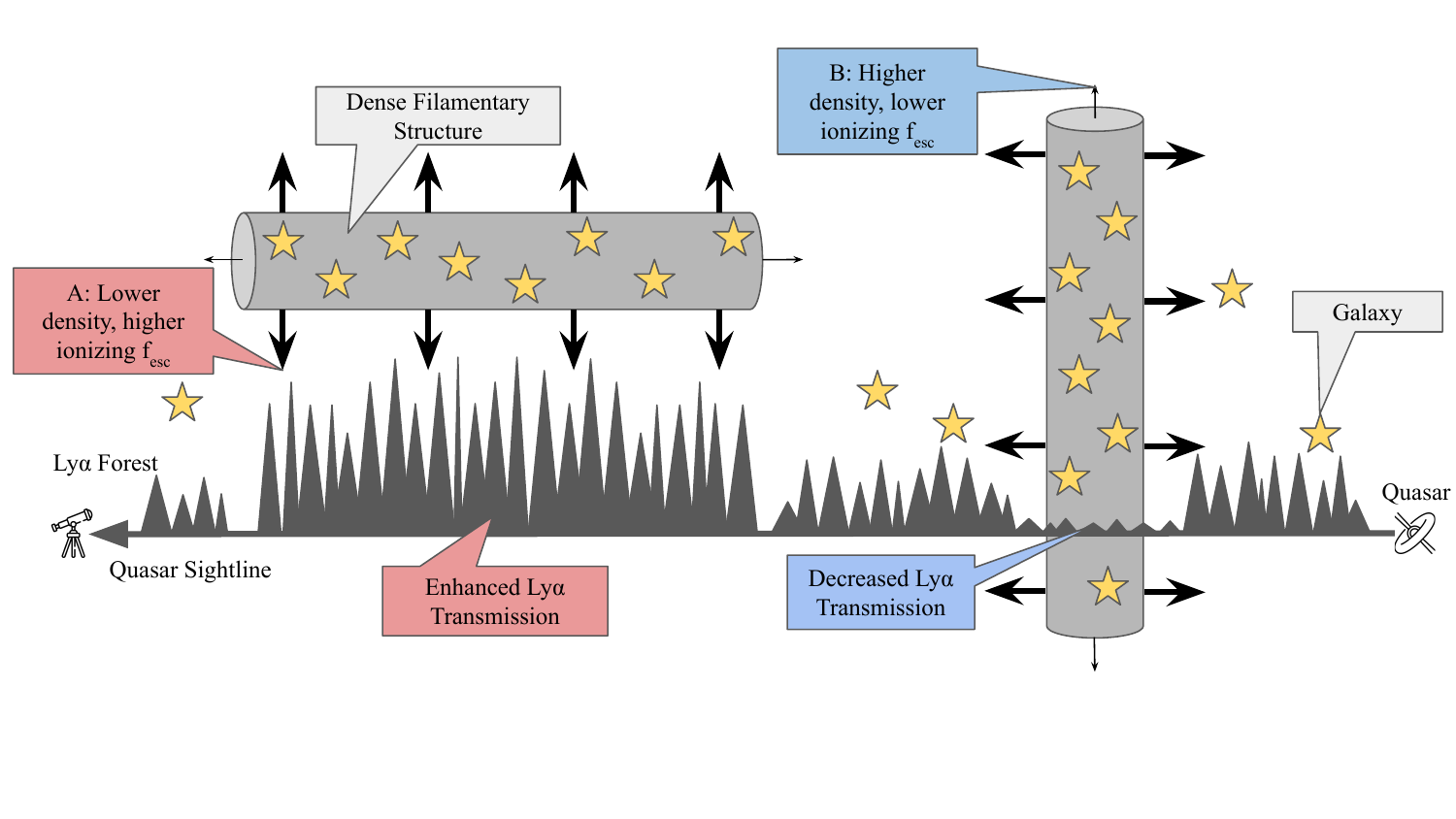}
    \caption{Illustrating the geometry of ionizing sources proposed in \cite{zhu2025galaxyunderdensitieshostclearest} as a possible origin for the enhanced-transmission feature in Figure \ref{fig:2dccf_observed}. In Geometry A (left), a filamentary structure of sources runs parallel to the quasar sightline. Ionizing photons preferentially leak in directions perpendicular to the filament and into the void that the sightline intersects.  Consequently, the Ly$\alpha$ forest transmission is enhanced, creating a feature in the 2D CCF at fixed $\Delta r/\lambda_{\rm mfp}$, spanning a long $\Delta d/\lambda_{\rm mfp}$.  By contrast, in Geometry B (right), a filament intersects the quasar sightline, creating a patch of absorption. Ref.~\cite{zhu2025galaxyunderdensitieshostclearest} noted features similar to Geometry A in their maps of [O \textsc{iii}] emitters.  In this paper, we examine this proposal and the nature of the highlighted 2D CCF feature in the right panel of Figure \ref{fig:2dccf_observed}.}
    \label{fig:schematic}
\end{figure}

 The right panel of Figure \ref{fig:2dccf_observed} shows the 2D CCF measurement of \cite{zhu2025galaxyunderdensitieshostclearest} across $z\approx 5.3-5.9$ obtained using both fields, J359 and J1306.  For reference, we also show the 2D CCF measured using each field individually in the left and middle panels. As in \cite{zhu2025galaxyunderdensitieshostclearest}, $\Delta r$ and $\Delta d$ are expressed in units of the ionizing photon mean free path, $\lambda_\mathrm{mfp}$, evaluated from a power-law fit to the measurements of \cite{Zhu2023}. Ref. \cite{zhu2025galaxyunderdensitieshostclearest} noted a conspicuous feature of enhanced transmission at transverse separation $\Delta r \approx 0.8~\lambda_{\rm mfp}$, spanning 4 consecutive pixels in line-of-sight distance ($\Delta d \approx 0.3-0.85~\lambda_{\rm mfp}$).  This feature is outlined with a cyan-dashed rectangle in the right panel. Using a radiative transfer simulation of reionization from \cite{Gangolli2024}, Ref. \cite{zhu2025galaxyunderdensitieshostclearest} generated 10,000 mock realizations of the 2D CCF to compare against their measurement.  They found that the enhanced-transmission feature was rare among their simulated realizations, with the peak $\bar{\delta}_\mathcal{T}$ alone occurring in less than $2 \%$ of the mock 2D CCFs.  They also interpreted the feature to be possible evidence of anisotropic ionizing photon escape from galaxies in a line-of-sight filament spatially offset from the quasar. 

An illustration of the mechanism proposed by \cite{zhu2025galaxyunderdensitieshostclearest} is illustrated in Geometry A of Figure~\ref{fig:schematic}, where a filamentary structure of sources lies parallel to a quasar sightline. In this scenario, the ionizing photons leak preferentially along directions perpendicular to the filament and into the void intersected by the quasar sightline.  In principle, this geometry could result in a long stretch of enhanced Ly$\alpha$ forest transmission at fixed $\Delta r/\lambda_{\rm mfp}$ in the 2D CCF, like the feature shown in Figure \ref{fig:2dccf_observed}.   By contrast, in Geometry B, the filament intersects the quasar sightline, resulting in a segment of forest absorption owing to the density enhancement inside the filament. Ref. \cite{zhu2025galaxyunderdensitieshostclearest} noted potential line-of-sight filamentary structures in their [O \textsc{iii}]-emitter maps and suggested that they might be the cause of the enhanced-transmission feature in their 2D CCF.  The aim of the present paper is to expand upon the models presented in \cite{zhu2025galaxyunderdensitieshostclearest} and examine the interpretation of the enhanced-transmission feature in more detail.  To this end, we use new radiative transfer simulations of reionization, including a model of anisotropic ionizing photon leakage.  This will allow us to assess whether scenarios like Geometry A can play a significant role in shaping the 2D CCF.      

The remainder of this paper is structured as follows. In Section~\ref{sec:methodology}, we discuss our implementation of anisotropic ionizing sources within the \textsc{FlexRT} radiative transfer framework. We also describe how we forward-model the observed 2D CCF. In Section~\ref{sec:results}, we present results from our simulated 2D CCFs and compare isotropic and anisotropic source models.  We also reassess the frequency of the enhanced-transmission feature noted by \cite{zhu2025galaxyunderdensitieshostclearest}. Section~\ref{sec:origin} discusses the effects of noise in the 2D CCF due to small sightline and galaxy samples. We offer concluding remarks in Section~\ref{sec:conclusion}. Throughout, we adopt a flat $\Lambda$CDM cosmology with $\Omega_m = 0.305$, $\Omega_\Lambda = 0.695$, $\Omega_b = 0.048$, and $h = 0.68$, consistent with the latest measurements \cite{Planck2018}. All distances are quoted in comoving $h^{-1}$Mpc (denoted $h^{-1}$cMpc) unless otherwise stated.

\section{Methodology}
\label{sec:methodology}
\subsection{Radiative Transfer Simulations}

We use the adaptive ray tracing radiative transfer (RT) code, \textsc{FlexRT}, to perform simulations of reionization.   We refer the reader to Ref.~\cite{Cain2024c} for details on the code methodology and testing.  In what follows, we employ a simulation setup similar to that used in Ref.~\cite{Gangolli2024}.  Our simulations are performed in post-processing on snapshots of a hydrodynamic simulation with box size $L=200~h^{-1}$ cMpc. The hydrodynamic simulation was run with the code of \cite{Trac2004-ra} and consists of 2 $\times$ $2048^3$ dark matter particles and gas cells.  The gas fields used for the mock Ly$\alpha$ forest sightlines, described below, have the native resolution of the hydrodynamic simulation, but the RT is performed on coarse-grained cells of size $\Delta x_{\rm cell} = 1 h^{-1}$ cMpc corresponding to a grid size of $N=200^3$.    This allows us to apply in our RT simulations the sub-grid ionizing photon opacity model described in Refs. \cite{Cain2021, Cain2022b}. In Appendix \ref{app:resolution}, we use a higher-resolution simulation to demonstrate that the coarse RT cell size does not affect our main conclusions about the 2D CCF. We will summarize this test within the main text of \S \ref{sec:mock_realizations_results}. As in Ref.~\cite{Gangolli2024}, the sources in our simulations are populated into halos extracted from a particle-particle-particle-mesh (P$^3$M) simulation with $N=3{,}600^3$ dark matter particles (run with the code of Ref.~\cite{Trac2015}) using the same initial conditions as the hydrodynamic simulation.   

The adaptive ray tracing algorithm is based on the \textsc{Healpix} framework of \cite{Abel2002}, with the ray merging scheme described in \cite{Cain2024c} (see also \cite{Trac2007} for a similar implementation).  Throughout this work, we use \textsc{Healpix} level $\ell = 1$ and track a maximum of $N_{\rm max}=48$ directions per cell (though we also test the sensitivity of our main conclusions to angular resolution in Appendix \ref{app:resolution}).  We also employ the monochromatic source approximation with photon energies $E=19$ eV, chosen to match the frequency-averaged photoionization cross section for a spectrum $I_\nu \propto \nu^{-1.5}$ between 1 and 4 Ry (where $I_\nu$ is the specific intensity and $\nu$ is frequency).  This spectrum broadly approximates the time-averaged spectrum in metal-poor stellar population synthesis models \cite{DAloisio2019}. We use abundance matching to the observed rest-frame ultraviolet (UV) luminosity function of \cite{Finkelstein2019} to assign a UV luminosity ($L_{\rm UV}$) to each galaxy in our simulations. We then assign ionizing emissivities proportional to $L_{\rm UV}$.

\begin{figure}[tbp]
    \centering
    \begin{subfigure}[t]{.8\textwidth}
        \centering
        \includegraphics[width=\textwidth]{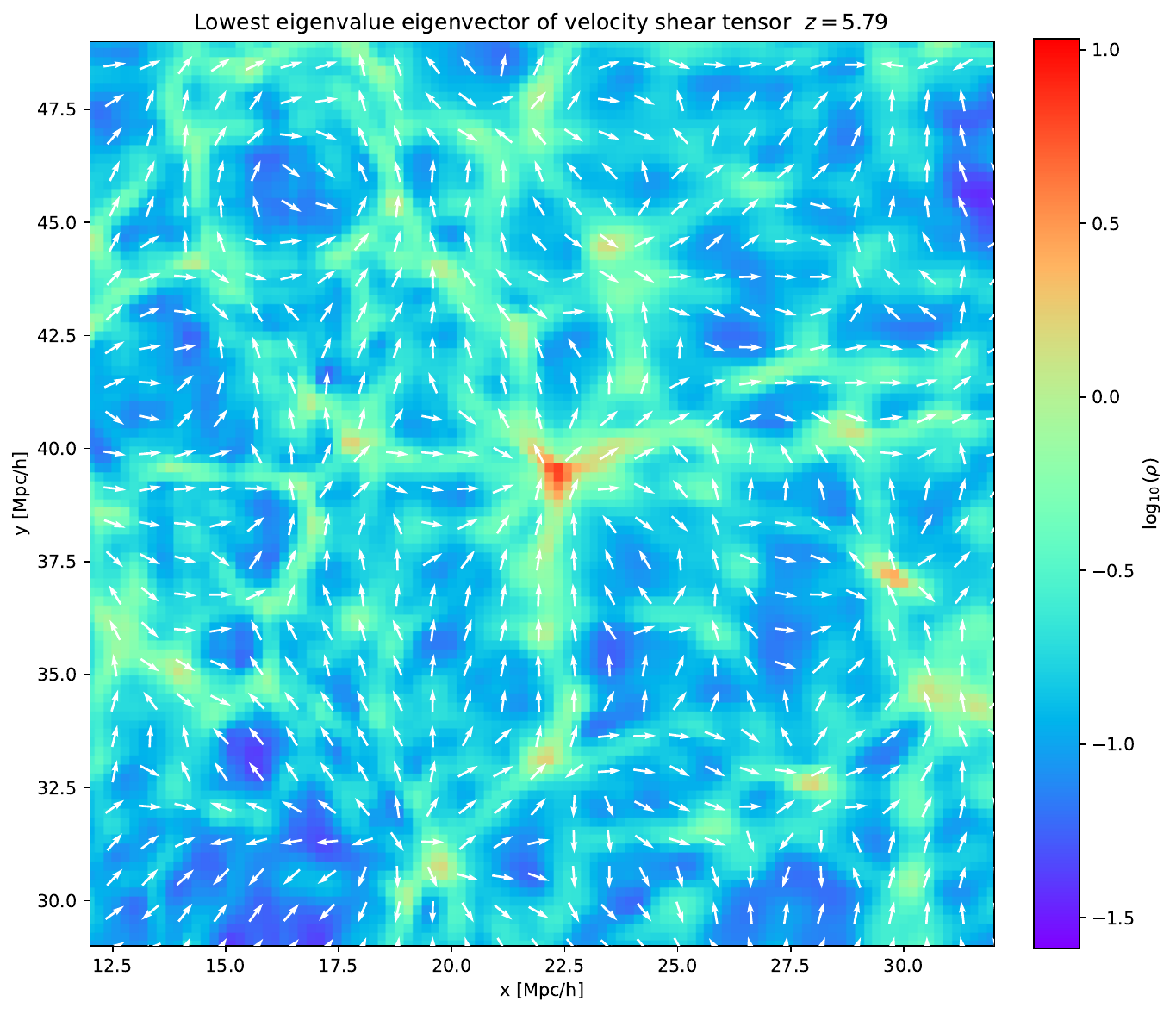}
    \end{subfigure}
    \begin{subfigure}[t]{0.8\textwidth}
        \centering
        \includegraphics[width=\textwidth]{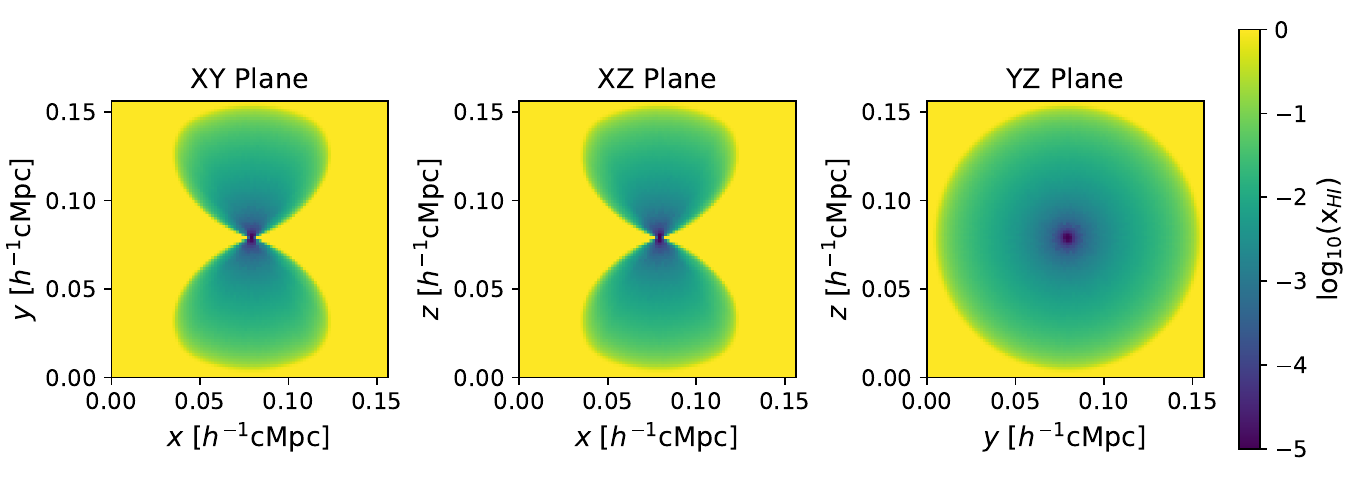}
    \end{subfigure}
    \caption{Illustration of the anisotropic emission model implemented into \textsc{FlexRT} for this work. {\bf Top:} Lowest-eigenvalue eigenvector grid ($\mathbf{\hat{e}}_{\rm fil}$) of the velocity shear tensor overlaid on a patch of the gas density field from our hydrodynamic simulation at $z = 5.79$. The patch spans $20\times20\,h^{-1}$ cMpc and averages density over a $0.59\,h^{-1}$ cMpc slab. The velocity fields are smoothed using a Gaussian kernel of width $R_s = 0.5\,h^{-1}$cMpc to suppress small-scale noise. For illustrative purposes, the eigenvectors are computed on a uniform grid rather than at individual source locations. These vectors approximately trace filamentary structures in the simulation. {\bf Bottom:} Slices of $\log_{10}(x_\mathrm{HI})$ through the XY, XZ, and YZ planes of an anisotropic Str\"omgren sphere test centered on a single source, with a suppression cone of half-angle $\sim 45^\circ$ aligned along the x-axis. The ionized bubble is elongated along y and z due to photon conservation, and the YZ plane remains circular as expected. In our cosmological RT simulations, the ionizing radiation is suppressed along the filamentary directions assigned to each source using the local eigenvector with the lowest eigenvalue.}
    \label{fig:method_illustrations}
\end{figure}

A central focus of this paper is the effect of anisotropic ionizing photon leakage from sources. Specifically, we aim to develop a model based on the proposal of Ref.~\cite{zhu2025galaxyunderdensitieshostclearest} that ionizing photons leak preferentially along underdense directions.  We therefore require a method to identify dense directions at the source locations along which to suppress ionizing emission. We identify the local filament axis via the velocity shear tensor following the approach of Ref.~\cite{Hoffman_2012}. We have also tested the tidal tensor method of \cite{Hahn_2007} and found consistent filament directions. We first smooth the simulation velocity field with a Gaussian kernel of width $R_s = 0.5\,h^{-1}$cMpc to suppress small-scale noise. Visually, we find that this scale captures both large- and small-scale cosmic web structure (see Figure~\ref{fig:method_illustrations}). We then use the smoothed velocity field, $\mathbf{v}(\mathbf{r})$, to calculate the velocity shear tensor,

\begin{equation}
\label{eq:shear_tensor}
\Sigma_{\alpha \beta} = -\frac{1}{2 H_0} \left( \frac{\partial v_\alpha}{\partial r_\beta} + \frac{\partial v_\beta}{\partial r_\alpha} \right),
\end{equation}
where $H_0$ is the Hubble constant, and $\alpha, \beta \in \{x, y, z\}$. The tensor's eigenvalues quantify the local expansion or contraction rate of the velocity field along each principal axis \citep{Hoffman_2012}. We diagonalize and compute the three eigenvalues $\lambda_1 \leq \lambda_2 \leq \lambda_3$, where $\lambda_1$ corresponds to the direction of least collapse (i.e., along the filament). To each source we assign the eigenvector corresponding to $\lambda_1$, which we denote $\mathbf{\hat{e}}_{\rm fil}$. This avoids having to classify sources by how many eigenvalues exceed a certain threshold, a classification that may change between snapshots for a source.
The directions of these eigenvectors visually trace filamentary structures, as can be seen in the top panel of Figure \ref{fig:method_illustrations}.\footnote{Refs. \cite{Codis_2015, Zhang_2013} used similar methods to map out filamentary structures.} There we visualize a small $20\times20\,h^{-1}$ cMpc patch of the gas density field averaged over a slab of thickness $0.59\,h^{-1}$ cMpc from our hydrodynamic simulation.  We overlay the corresponding eigenvector direction field. Each arrow indicates the filament direction that would be assigned to a source if one were located there.

We have modified \textsc{FlexRT} to implement anisotropic emissions.  As in the original code, rays are cast into directions specified by \textsc{HealPix} pixels \cite{Gorski1999}.  At each time step, the \textsc{HealPix} spheres are rotated randomly to avoid numerical artifacts.  For each potential ray direction, $\mathbf{\hat{n}}$, we compute its dot product with the filament vector assigned to the source, $|\mathbf{\hat{n}} \cdot \mathbf{\hat{e}}_{\rm fil}|$. If the dot product exceeds a threshold, $\mu_{\rm cut}$, that $\mathbf{\hat{n}}$ direction is tagged for suppression. This results in a bi-conical emission geometry. Because \textsc{FlexRT} combines all sources within an RT cell into a single emitter, a direction is suppressed if it falls within the cone of any source in that cell; i.e., the suppressed region is the union of the individual sources' cones. For this study, we choose a cone with a half-angle of $45^\circ$, the angle at which a direction transitions from being more filament-aligned to more filament-perpendicular relative to $\mathbf{\hat{e}}_{\rm fil}$. After a direction is tagged for suppression, we assign a weight $w$, while directions that are not tagged retain $w = 1$. In this work, we choose $ w = 0$ for suppressed directions. To ensure photon conservation, we compute a renormalization factor,

\begin{equation}
    R = \frac{N_{\mathrm{pix}}}{\sum_{i=1}^{N_{\mathrm{pix}}} w_i},
\end{equation}
where $N_{\rm pix}$ is the number of \textsc{HealPix} pixels. Each pixel's ray is then multiplied by $w_{\mathrm{eff},i} = w_i \cdot R$, so unsuppressed directions increase in intensity to conserve the total photon flux. If all directions of a source cell are suppressed, that cell emits no ionizing photons. The bottom row of Figure \ref{fig:method_illustrations} visualizes this anisotropic emission scheme applied to an idealized Str\"omgren sphere test. This test was performed in a box with $L_{\rm box} = 0.156\,h^{-1}\,\mathrm{cMpc}$ and $100^3$ RT cells. The box was initialized with a homogeneous isothermal neutral hydrogen field at density $n_{\rm H} = 10^{-3}\,\mathrm{cm^{-3}}$ and temperature $T = 10^4\,\mathrm{K}$. We placed a single monochromatic source at the box center with emissivity $\dot{N}_{\rm ion} = 5\times10^{48}\,\mathrm{photons\,s^{-1}}$ at $13.6\,\mathrm{eV}$.  The test was run for $527$ Myr.  To save computational time, we applied a reduced speed of light of $\tilde{c} = 0.01\,c$ for this test. (All other RT simulations in this paper use the full speed of light.) The cone of suppression was aligned with the x-axis. In the slices shown in Figure~\ref{fig:method_illustrations}, the ionized bubble takes an hourglass shape and is elongated along the $y$ and $z$ axes in the XY and XZ planes, while the YZ plane remains circular as expected. The ionized lobes are not perfectly conical because of the ray sampling close to the suppression angle.  The \textsc{Healpix} sphere is randomly rotated at each time step and angles very close to the sharp suppression boundaries are not sampled with rays at each time step.    

Our simulation suite contains two source models. The first is our fiducial model in which $\dot{N}_\mathrm{ion} \propto L_\mathrm{UV}$, adopting the same ionizing-luminosity prescription as the simulation used in Ref.~\cite{zhu2025galaxyunderdensitieshostclearest}. We also include a rare source model with an $M_\mathrm{UV}$ cut of $-18$ (also with $\dot{N}_\mathrm{ion} \propto L_\mathrm{UV}$), to test whether a more clustered ionizing source population is better at recovering the 2D CCF transmission feature of \cite{zhu2025galaxyunderdensitieshostclearest}. With fewer, individually brighter sources, each source's emission geometry contributes more directly to its surroundings and is less diluted by neighboring emitters, making the rare-source model the most favorable case for detecting an effect of anisotropic emission. We therefore run both models with isotropic emission, and apply anisotropic emission to the rare-source model for our main analysis.

\begin{figure}[h]
    \centering
    \includegraphics[width=0.75\textwidth]{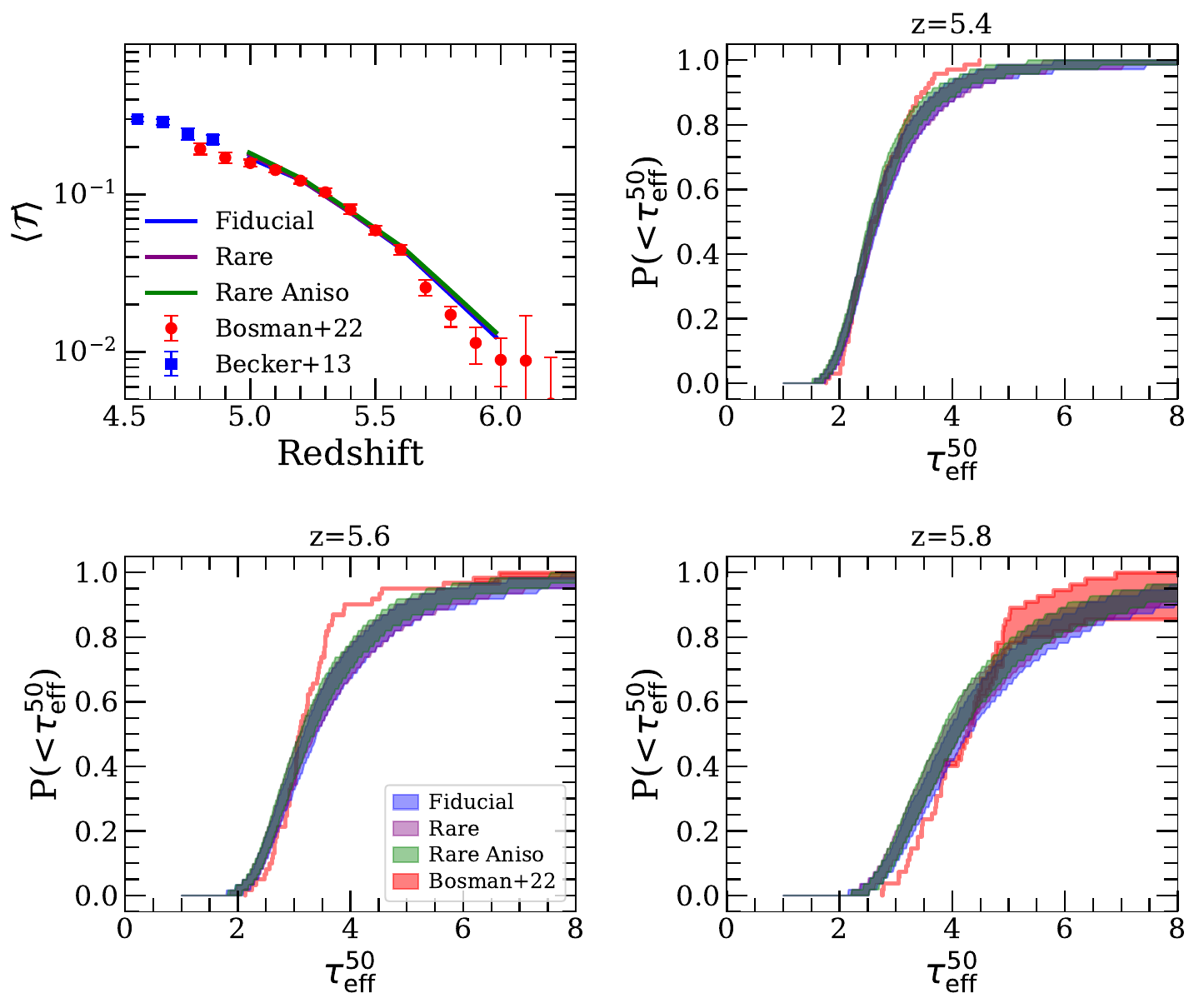}
    \caption{Calibrating our reionization simulations to the observed mean transmission and $\tau_{\rm eff}^{50}$ fluctuations of the Ly$\alpha$ forest. \textbf{Top Left:} Mean transmission versus redshift for the \textsc{Fiducial Isotropic}, \textsc{Rare Isotropic}, and \textsc{Rare Anisotropic} models compared against observational measurements from Ref.~\cite{Becker2013} and Ref.~\cite{Bosman_2022}.
    \textbf{Remaining Panels:} Cumulative probability distribution function of $\tau_\mathrm{eff}^{50}$ for each model at $z=5.4$, $5.6$, and $5.8$, shown as the 20th--80th percentile range across bootstrap realizations, compared to the observed distributions of Ref.~\cite{Bosman_2022}. The global ionizing emissivity as a function of redshift in the simulations is adjusted by trial and error to achieve qualitative agreement with these observations. 
    }
    \label{fig:calibration}
\end{figure}

To model the Ly$\alpha$ forest, 4,000 skewers with random starting positions and random directions are traced throughout the box's gas cells to simulate quasar sightlines. Each ionized cell is rescaled by \textsc{FlexRT} quantities assuming photoionization equilibrium. At a given gridpoint in velocity space, we compute the optical depth contribution of each hydrodynamic cell using the Voigt profile approximation of \cite{TepperGarcia2006}. To correct for the $\sim10$\% effects of temperature-density variations on scales below our RT cell resolution, we apply the temperature-density sub-grid model of \cite{Cain2023}. We also apply the mean transmission numerical resolution correction in Appendix A of \cite{2018MNRAS.473..560D}. All of our models are calibrated by adjusting the global ionizing emissivity as a function of redshift until they approximately reproduce the mean Ly$\alpha$ transmission and the distribution of $\tau_\mathrm{eff}^{50}$ fluctuations measured by \citep{Bosman_2022}. The top-left panel of Figure \ref{fig:calibration} displays the final calibrated mean forest transmissions, $\langle \mathcal{T}\rangle$, in each model as a function of redshift, compared against measured values.  The remaining panels compare the calibrated $\tau_\mathrm{eff}^{50}$ distributions against the measured cumulative distributions in three redshift bins. Notably, the model distributions are somewhat wider than the measured distributions. This is particularly evident at $z=5.4$ and $z=5.6$. 

\subsection{Forward-Modeling the 2D CCF of Zhu et al. (2026)}
\label{sec:mock_realizations}

We select a cylindrical volume of halos around each of the 4,000 mock forest sightlines in our simulations.  The length of each cylinder is one box-length ($200~h^{-1}$ cMpc).  We apply the same field mask used in Ref. \cite{zhu2025galaxyunderdensitieshostclearest} which selects galaxies whose transverse distance $\Delta r$ from the sightline lies within an annulus of inner radius $1.5\,h^{-1}\,\mathrm{cMpc}$ and outer radius $\lambda_\mathrm{mfp}(z)$. For the latter, we follow \cite{zhu2025galaxyunderdensitieshostclearest} and use a cubic interpolation of the $\lambda_\mathrm{mfp}(z)$ measurements of \cite{Zhu2023}. The outer radius is capped at $10.7\,h^{-1}\,\mathrm{cMpc}$ to match the spatial extent of the survey field of view. The inner cut approximates the gap in the NIRCam WFSS coverage centered on each quasar~\cite{zhu2025galaxyunderdensitieshostclearest}. 

We adopt two methods to forward-model the 2D CCF. The first method reproduces the method of \cite{zhu2025galaxyunderdensitieshostclearest}, while the second method introduces more realism in two important ways: (1) we construct light cones to better model the redshift evolution along forest sightlines; (2) our mock sightlines are selected on $\tau_{\rm eff}^{50}$ centered at $z\approx 5.7$ to more closely match the selection of the actual sightlines used in \cite{zhu2025galaxyunderdensitieshostclearest}. As we will see below, both improvements to the modeling are critical for assessing the agreement between the modeled 2D CCF and the observed one.  

\begin{itemize}
\item
{\textsc{Zhu et~al.\ (2026)} Method:} In this method, we follow the modeling approach of \cite{zhu2025galaxyunderdensitieshostclearest} to construct a baseline model for direct comparison to their results.  Ref.~\cite{zhu2025galaxyunderdensitieshostclearest} randomly sampled 100 out of the 4,000 sightlines from the simulations of \cite{Gangolli2024}.  They then selected the 50 most transmissive sightlines from their subsample and randomly drew pairs to generate 10,000 realizations of the 2D CCF. This procedure generally yields sightlines with $\tau_{\rm eff}$ in the bottom 50th percentile, i.e. the transmissive half of the distribution. This was repeated at three snapshots, $z = 5.4$, $5.6$, and $5.8$, which span the redshift range of the observed sightlines, $z = 5.3$--$5.9$.   At each redshift, the $M_\mathrm{UV}$ threshold was adjusted to set the mean number of galaxies per sightline.  In our implementation, we match the average number of [O~\textsc{iii}] emitters observed in the J1306 and J359 fields from \cite{zhu2025galaxyunderdensitieshostclearest}. The fields of J359 and J1306 have 22 and 23 galaxies, respectively, for an average of 22.5 galaxies per field.  This is less than the 30 on average per field used in \cite{zhu2025galaxyunderdensitieshostclearest}. However, we find that this makes little difference in our 2D CCF and, as we shall demonstrate in the next section, we are able to reproduce their main modeling results. We note that the comoving pathlength corresponding to the $z=5.3$--$5.9$ window used in the observational measurement of \cite{zhu2025galaxyunderdensitieshostclearest} is $189~h^{-1}$ cMpc, which is similar to the $200~h^{-1}$ cMpc lengths of our cylindrical volumes. We compute the 2D CCF using all selected galaxy-forest-pixel pairs across the three redshift snapshots. The transmission contrast, $\delta_{\mathcal{T}} = \mathcal{T}/\langle \mathcal{T} \rangle -1$ is computed for each pair and then averaged in bins of $(\Delta r, \Delta d)$. 

\item
{\textsc{Lightcone} Method:}  As a first step, we construct 4,000 skewers of length $200~h^{-1}$ cMpc (each spanning $z = 5.30$--$5.93$) by stitching together Ly$\alpha$ forest segments from {\it the same skewer} through the $z = 5.4$, $5.6$, and $5.8$ snapshots of the simulation. Importantly, in each case the segments stitched together have the same initial starting location and direction, such that the density and velocity fields of the gas, as well as the surrounding halos, are spatially contiguous up to the redshift jumps at the boundaries.   We then rescale each pixel along the skewer under the assumption of photoionization equilibrium by a constant factor that is determined by matching the mean transmission of the pixel (across 4,000 sightlines) to the observed value at the redshift of the pixel.  For the observed values, we use a cubic interpolation of the measurements of Ref.~\cite{Bosman_2022}.  The rescaling factors are in the range of 0.78--1.61.  This procedure yields a more continuous evolution of the transmission across the redshifts spanned by the skewers.  Finally, we select skewers among our sample of 4,000 based on their $\tau_\mathrm{eff}^{50}$ values measured over the same window as in \cite{Christenson2023}, $z = 5.632$--$5.794$.  We adopt the opacity range $\tau_\mathrm{eff}^{50}\in[2.42, 2.92]$ for our selection, which is centered on $\tau_{\mathrm{eff}}^{50} = 2.67$.  This is similar to the $\tau_{\mathrm{eff}}^{50}=2.662$ and $2.680$ of J1306 and J359, respectively, measured across the same redshift interval \cite{Christenson2023}. This procedure yields $\approx 400$ sightlines (out of 4,000) per model. For each model, the $M_\mathrm{UV}$ threshold is adjusted to select 22.5 galaxies on average per light cone. We then draw 10,000 random pairs of light cones and from each pair compute the 2D CCF. We emphasize that this method attempts to closely model the forest transmission selection applied to the observed sightlines, J359 and J1306.  

\end{itemize}

Although we implement a simple UV magnitude selection for galaxies, we have also tested an empirical model by Ref. \cite{Endsley2023} for populating our halos with [O~\textsc{iii}] emitters. This model relates the rest-frame UV magnitude to the total [\OIII]+H-beta equivalent width, and uses empirically calibrated values for the [\OIII]5007/H-beta flux ratio \cite{2023A&A...677A.115C, 2023ApJ...955...54S}.  We populated [O~\textsc{iii}] emitters into our mock sightlines (adopting the \textsc{Lightcone} Method) and we selected emitters with empirically motivated criteria, randomly down-sampled to match the observed counts in \cite{zhu2025galaxyunderdensitieshostclearest}.  We found that the 2D CCF obtained with this procedure is very similar to our main results (presented below), demonstrating that our conclusions are robust to the choice of survey-source modeling.  For simplicity, we use the UV magnitude threshold approach in all results presented below. Previous studies have also found that the galaxy/forest CCF is relatively insensitive to the details of the [O~\textsc{iii}] emitter modeling \citep{2025OJAp....851666G, conaboy2026impactsourcesurveymodelling}. 

\section{Results}
\label{sec:results}

\subsection{The Galaxy-Forest 2D Cross-Correlation}
\label{sec:mock_realizations_results}

\begin{figure}[tbp]
    \centering
    \includegraphics[width=0.65\textwidth]{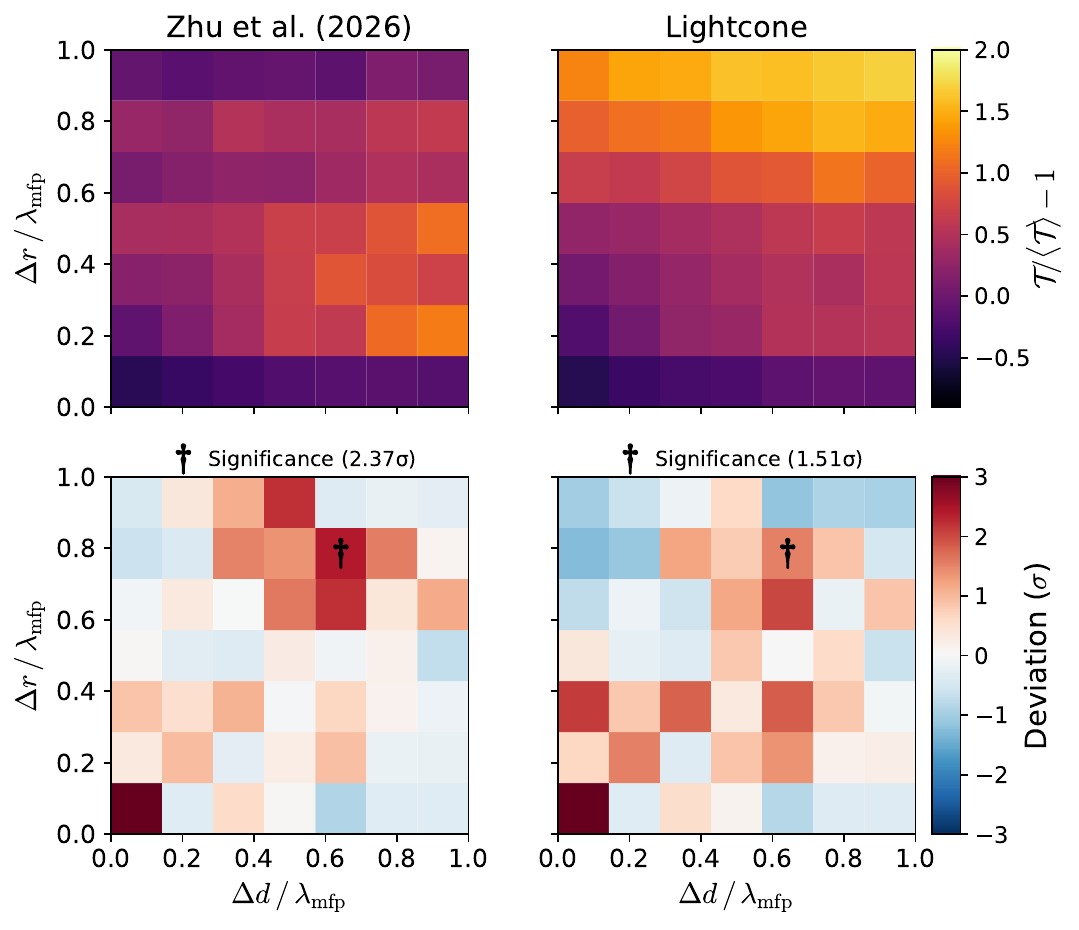}
    \caption{Galaxy--Ly$\alpha$ forest 2D CCFs from our radiative transfer simulations, computed from pairs of sightlines in our \textsc{Fiducial Isotropic} model. The left panels correspond to the \textsc{Zhu et~al.\ (2026)} Method, which follows the modeling procedure used in \cite{zhu2025galaxyunderdensitieshostclearest}. The right panels show our \textsc{Lightcone} Method, which models in more detail the redshift-evolution along forest sightlines and better matches the $\tau_\mathrm{eff}^{50}(z=5.7)$ selection criterion that was applied to J359 and J1306.  The bottom row shows the corresponding significance maps relative to the observed 2D CCF (see Equation~\ref{eq:significance} and main text).  Using the \textsc{Lightcone} Method, we qualitatively recover the enhanced transmission feature at large $\Delta r/\lambda_{\rm mfp}$ that is seen in the observed 2D CCF (Fig. \ref{fig:2dccf_observed}).  This feature arises because (1) the forest sightlines are selected to be highly transmissive at $z\approx 5.7$; (2) binning by $\Delta r/\lambda_{\rm mfp}$ results in the $\Delta r/\lambda_{\rm mfp}\sim 1$ bins being populated only by $z\sim 5.7$ galaxies.   These results highlight the importance of detailed forward-modeling for interpreting the 2D CCF and assessing its agreement with simulations.}
    \label{fig:mock_realizations_window}
\end{figure}

\begin{figure}[t]
    \centering
        \includegraphics[width=1.0\textwidth]{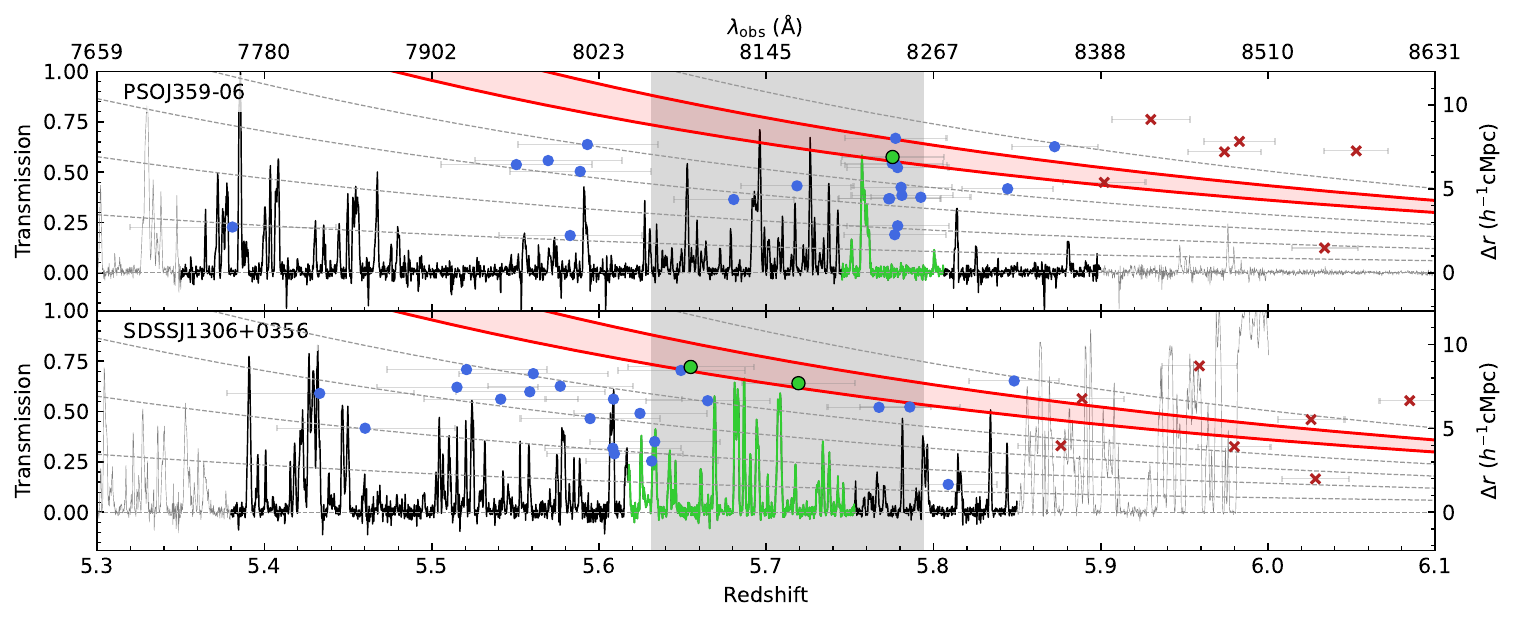}
        \caption{Ly$\alpha$ forest transmission spectra of PSOJ359--06 (\textbf{top}) and SDSSJ1306+0356 (\textbf{bottom}) as a function of redshift, adapted from Ref.~\cite{zhu2025galaxyunderdensitieshostclearest}. Black and green portions of the spectra were used in their measurement of the 2D CCF. Blue circles mark [O~\textsc{iii}] emitters with their transverse distance to the sightline provided on the right vertical axis.  The gray dashed lines show the $\Delta r/\lambda_{\rm mfp}$ bins used to compute the 2D CCF. Each bin corresponds to a row of fixed $\Delta r/\lambda_{\rm mfp}$ in the 2D CCF shown in Figure \ref{fig:2dccf_observed}.  The bin edges bend upward toward low redshift because $\lambda_\mathrm{mfp}$ increases rapidly with cosmic time. Green circles denote galaxies falling within the enhanced $\bar{\delta}_{\mathcal{T}}$ row which is outlined in cyan in the right panel of Figure \ref{fig:2dccf_observed}. Note that 3 galaxies in total (1 from J359, 2 from J1306) contribute to this row in the 2D CCF. Red X’s mark [O~\textsc{iii}] emitters excluded from the analysis of \cite{zhu2025galaxyunderdensitieshostclearest}. The horizontal bars attached to galaxies denote $\pm\lambda_\mathrm{mfp}$ in the line-of-sight direction to show the furthest extents reached by the galaxies in the 2D CCF. The green segments of the forest spectra mark the transmission contributing to the row of enhanced transmission in the 2D CCF. The gray-shaded region marks the $50\,h^{-1}\mathrm{cMpc}$ window centered at $z=5.7$ over which J359 and J1306 were both selected to be highly transmissive. }
        \label{fig:quasar_spectra}
\end{figure}

The top panels of Figure \ref{fig:mock_realizations_window} show the 2D CCF in our \textsc{Fiducial Isotropic} source model from the two methods described in the last section. The left and right panels correspond to the \textsc{Zhu et~al.\ (2026)} Method of \cite{zhu2025galaxyunderdensitieshostclearest} and our \textsc{Lightcone} Method, respectively.  The former is broadly consistent with the model results presented in \cite{zhu2025galaxyunderdensitieshostclearest}. However, the 2D CCFs are notably different between the two methods, with the \textsc{Lightcone} Method showing enhanced transmission at large transverse separation, $\Delta r/\lambda_{\rm mfp}$.  The source of this difference can be seen by visually inspecting the observed sightlines and the assignment of galaxies to the $\Delta r/\lambda_{\rm mfp}$ bins. Figure \ref{fig:quasar_spectra} shows the forest spectra of J359 (top) and J1306 (bottom).  The circles show [O \textsc{iii}] emitters used in the 2D CCF measurement of \cite{zhu2025galaxyunderdensitieshostclearest}.  The gray dashed curves correspond to rows of fixed $\Delta r /\lambda_{\rm mfp}$ in the 2D CCF. These curves bend upward toward lower $z$ because $\lambda_{\rm mfp}$ increases with cosmic time.  The red shaded bin corresponds to the row of enhanced transmission in the 2D CCF identified by \cite{zhu2025galaxyunderdensitieshostclearest} and interpreted by them as evidence of anisotropy in the ionizing radiation field.  The green circles denote [O \textsc{iii}] emitters contributing to the 2D CCF in that row.

\begin{figure}[tbp]
    \centering
    \includegraphics[width=0.8\textwidth]{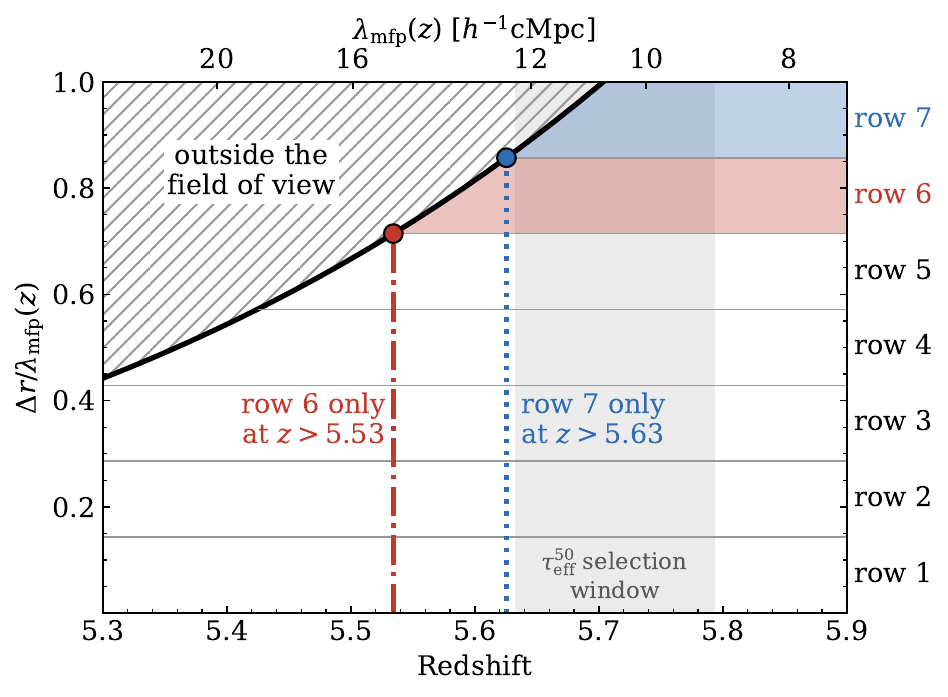}
    \caption{Illustrative diagram showing how only $z\gtrsim 5.5$ galaxies can populate the largest $\Delta r/\lambda_{\rm mfp}$ rows of the 2D CCF in the methodology of \cite{zhu2025galaxyunderdensitieshostclearest}. The gray shading marks the redshift window over which J359 and J1306 were selected to have low $\tau^{50}_{\rm eff}$. Galaxies in rows 6 and 7 lie preferentially closer to highly transmissive segments of the forest, leading to the enhanced $\bar{\delta}_{\rm \mathcal{T}}$ feature discussed by \cite{zhu2025galaxyunderdensitieshostclearest} (see Fig. \ref{fig:2dccf_observed}).  }
    \label{fig:binning_schematic}
\end{figure}

\begin{figure}[t]
    \centering
    \includegraphics[width=0.65\textwidth]{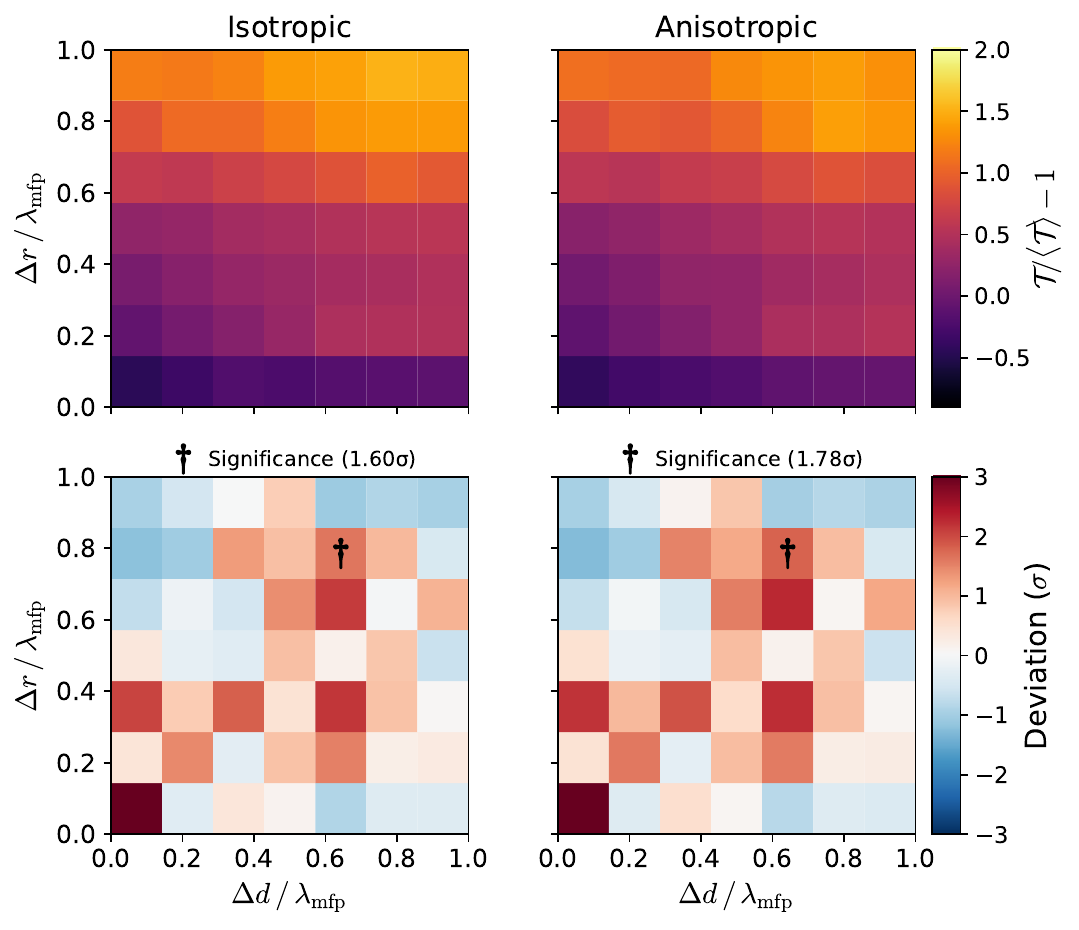}
    \caption{Comparing galaxy--Ly$\alpha$ forest 2D CCFs in our \textsc{Rare Isotropic} (left) and \textsc{Rare Anisotropic} (right) models.  In both cases, we use our \textsc{Lightcone} Method to construct mock sightlines.   The two models yield very similar 2D CCFs and significance maps, indicating that anisotropic ionizing sources do not play a role in generating the enhanced transmission feature at large $\Delta r/\lambda_{\rm mfp}$ identified by \cite{zhu2025galaxyunderdensitieshostclearest} in their measurement. Comparing the left panels of this figure to the right panels of Figure \ref{fig:mock_realizations_window} also indicates that the 2D CCF is not very sensitive to the ionizing source clustering for models at fixed mean forest transmission.}
    \label{fig:significance_map_window}
\end{figure}

Because the survey field of view has a maximum transverse separation of $\Delta r \approx 10.7\,h^{-1}$ cMpc, and $\lambda_{\rm mfp}(z)$ reaches this value at $z\approx 5.7$, only $z\gtrsim5.5$ galaxies can populate the largest two $\Delta r/\lambda_{\rm mfp}$ bins (corresponding to the sixth and seventh rows of the 2D CCF in Fig. \ref{fig:2dccf_observed}). In the \textsc{Lightcone} Method, the mock sightlines are selected to be highly transmissive over the redshift window $z = 5.632$--$5.794$ (gray shading), just like the observed sightlines J359 and J1306 in Figure \ref{fig:quasar_spectra}.  Galaxies in the outer rows of the 2D CCF therefore preferentially sample the most transmissive segments of the forest. This effect is further illustrated in Figure~\ref{fig:binning_schematic}, which diagrams the binning in $\Delta r/\lambda_{\rm mfp}$. The black curve traces the outer field-of-view limit in $\Delta r/\lambda_{\rm mfp}$ as a function of redshift. Because the fixed field of view is smaller than $\lambda_{\rm mfp}$ at lower redshifts, rows 6 and 7 can only be populated with galaxies at $z \gtrsim 5.53$ and $z \gtrsim 5.63$, respectively, as indicated by the vertical lines.  Galaxies in these bins are preferentially closer to the transmissive window (shaded in gray). 

As we will see, this effect -- and not anisotropic ionization geometry -- is responsible for the horizontal transmission feature in the observed 2D CCF, highlighted in Figure \ref{fig:2dccf_observed}. We also see this pattern in the simulated 2D CCF using our \textsc{Lightcone} Method (right panel of Figure~\ref{fig:mock_realizations_window}). Another effect that is important for understanding the observed 2D CCF of \cite{zhu2025galaxyunderdensitieshostclearest} is noise from small sightline and galaxy samples, which we will discuss at length in \S \ref{sec:origin}. By contrast, the \textsc{Zhu et~al.\ (2026)} Method constructs the 2D CCF by sampling $200~h^{-1}$cMpc-long skewers at each redshift, $z=5.4$, $5.6$, and $5.8$.  It assigns a fixed $\lambda_\mathrm{mfp}(z)$ across the entire sightline at each redshift.  Most importantly, although the sightlines are selected to be in the transmissive half of the distribution at each redshift, they are not constrained to be highly transmissive at $z=5.7$.  Hence, the galaxies in the outer rows of the 2D CCF are not preferentially co-located with the most transmissive segments of the sightlines, i.e. this modeling method misses a crucial aspect of the actual 2D CCF measurement.  This discussion highlights the importance of detailed forward-modeling for assessing the agreement of simulations with the measured 2D CCF. 

Ref.~\cite{zhu2025galaxyunderdensitieshostclearest} quantified the significance of deviations between the measured 2D CCF and their models using the statistic 
\begin{equation}
\label{eq:significance}
\sigma = \frac{\bar{\delta}_{\mathcal{T},\mathrm{obs}} - \langle \bar{\delta}_{\mathcal{T},\mathrm{mock}} \rangle}{\sigma_\mathrm{mock}},
\end{equation}
where $\bar{\delta}_{\mathcal{T},\mathrm{obs}}$ is the observed mean transmission contrast in a given $(\Delta r, \Delta d)$ pixel, $\langle \bar{\delta}_{\mathcal{T},\mathrm{mock}} \rangle$ is the ensemble-averaged mean of the mock realizations in that pixel, and $\sigma_\mathrm{mock}$ is the standard deviation of the mock ensemble per pixel. The bottom panels of Figure \ref{fig:mock_realizations_window} show this statistic as a function of transverse and radial galaxy-forest separation. Within the rectangular strip of pixels containing the enhanced transmission feature, \cite{zhu2025galaxyunderdensitieshostclearest} identified a pixel of largest deviation from their model at $(\Delta r, \Delta d) \sim (0.8, 0.6)\,\lambda_\mathrm{mfp}$. Here, and in all subsequent figures, this pixel is marked with a dagger.\footnote{We find a higher significance in the $(\Delta r, \Delta d) \sim (0.07, 0.07)\,\lambda_\mathrm{mfp}$ pixel than Ref.~\cite{zhu2025galaxyunderdensitieshostclearest} find in the same pixel. At this pixel, $\langle \bar{\delta}_{\mathcal{T},\mathrm{mock}} \rangle$ is similar in both studies, so our higher significance is driven by a lower $\sigma_\mathrm{mock}$. We disregard this pixel since only one galaxy contributes to it across both observed sightlines, making it most susceptible to the sparse-sampling effect described in Section~\ref{sec:origin}.}
Ref.~\cite{zhu2025galaxyunderdensitieshostclearest} reported the magnitude of deviation at this pixel as $\sim2.5\sigma$ (98.4th percentile). Using their \textsc{Zhu et~al.\ (2026)} Method on our \textsc{Fiducial Isotropic} source model, we recover a similar value of $2.37\sigma$. Ref. \cite{zhu2025galaxyunderdensitieshostclearest} used this value to quantify a tension between their model and the measured 2D CCF. 

We find, however, that the significance is sensitive to the details of the modeling and the mock sightline selection. The bottom-right panel of Figure \ref{fig:mock_realizations_window} shows the significance map using the \textsc{Lightcone} Method (again in our \textsc{Fiducial Isotropic} model). In this case, the maximum significance pixel takes on a value of $1.51\sigma$. This diminishing of the significance holds in all of our source models. Using the \textsc{Zhu et~al.\ (2026)} Method, we find $2.92\sigma$ and $2.99\sigma$ for the maximum significance pixel in the \textsc{Rare Isotropic} and \textsc{Rare Anisotropic} models, respectively.  These numbers fall to $1.60\sigma$ and $1.78\sigma$ using the \textsc{Lightcone} Method. Note that the \textsc{Lightcone} modeling alleviates the tension at large $\Delta r/\lambda_{\rm mfp}$, but the significance map still exhibits fluctuations throughout. These fluctuations owe to sampling the 2D CCF with a relatively small number of galaxies and sightlines. We will return to this topic in \S \ref{sec:origin}.  

Another key finding is that our results are relatively insensitive to the source clustering for models at fixed mean forest transmission.  The top-left and bottom-left panels of Figure \ref{fig:significance_map_window}, respectively, show the 2D CCF and significance map in the \textsc{Rare Isotropic} source model using the \textsc{Lightcone} Method. These panels can be compared against the \textsc{Fiducial Isotropic} model in the top-right and bottom-right panels of Figure \ref{fig:mock_realizations_window}. We find similar results despite the fact that the source clustering is very different between these two models. The broad insensitivity of these maps to the source model owes to the fact that they have been calibrated to the same mean transmission, an effect which has been noted previously in other studies of the galaxy-forest cross-correlation \cite{Gangolli2024, 2025OJAp....8E.116G, 2025OJAp....851666G, conaboy2026impactsourcesurveymodelling}.  

We now turn to the question of anisotropic ionizing emissions.  As discussed in \S \ref{sec:intro}, Ref. \cite{zhu2025galaxyunderdensitieshostclearest} suggested that the key missing ingredient in their reionization models was anisotropic sources, i.e. that anisotropy should yield a 2D CCF more in accord with their measurement.  The left and right columns of Figure \ref{fig:significance_map_window} compare the \textsc{Rare Isotropic} and \textsc{Rare Anisotropic} models using our \textsc{Lightcone} Method. The mean 2D CCFs and significance maps of the two \textsc{Rare} models are very similar. We are thus led to conclude that anisotropic ionizing emission preferentially along directions orthogonal to filaments (as implemented here) does not play a role in generating the enhanced transmission feature identified by \cite{zhu2025galaxyunderdensitieshostclearest}. In the next section, we examine why the 2D CCF is so similar between our \textsc{Rare Isotropic} and \textsc{Rare Anisotropic} models.  

\begin{figure}[t]
    \centering
    \includegraphics[width=0.9\textwidth]{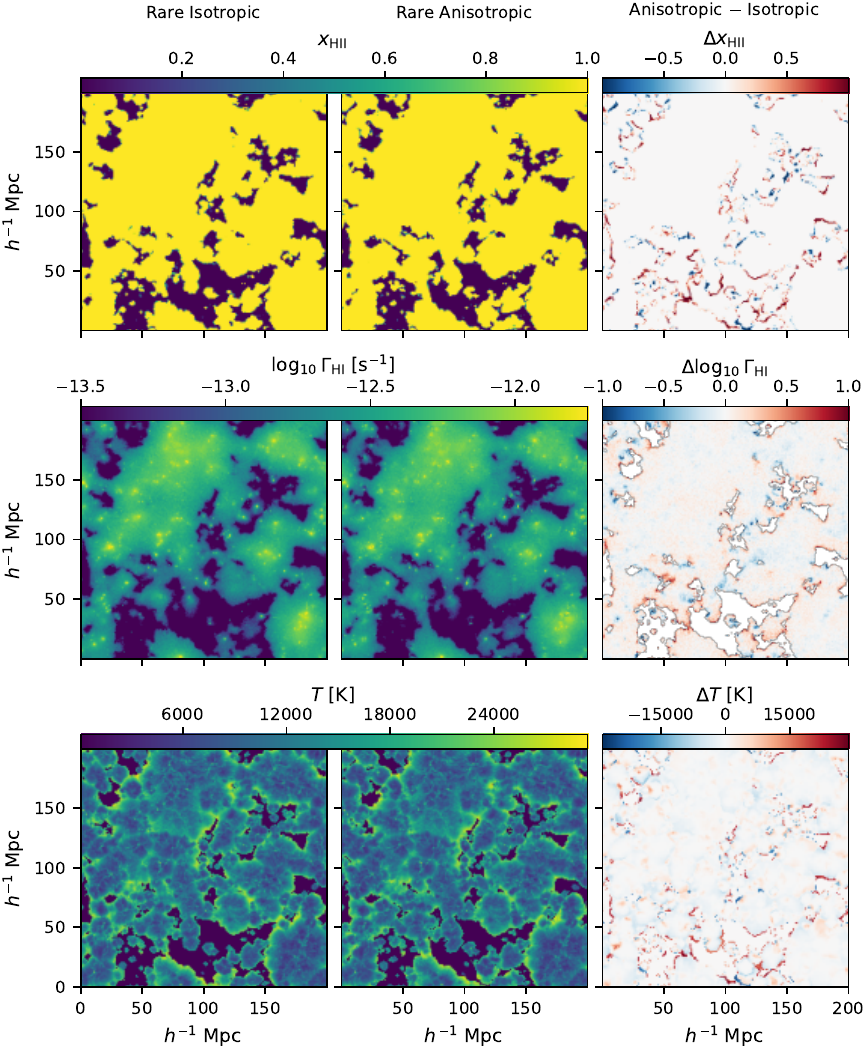}
    \caption{2D slices of the ionized hydrogen fraction ($x_\mathrm{HII}$, \textbf{top}), photoionization rate ($\log_{10}\Gamma_\mathrm{HI}$, \textbf{middle}), and temperature ($T$, \textbf{bottom}) at $z=5.79$ in our 200 $h^{-1}$cMpc box. Each slice is one RT cell thick (1 $h^{-1}$cMpc). The left and middle panels show the \textsc{Rare Isotropic} and \textsc{Rare Anisotropic} models, respectively, while the right panels show their difference (aniso $-$ iso). The colorbar of the $\Gamma_{\rm HI}$ row is clipped to $-13.5 \le \log_{10}\Gamma_{\rm HI} \le -11.75$, and its difference panel is clipped at $\pm 1$ dex. We find that isotropic and anisotropic models are broadly similar at these epochs visually.  We attribute this to the locally coherent anisotropic emissions of filamentary structures averaging out because many filamentary directions are sampled within an attenuation length of the ionizing radiation field.}
    \label{fig:slice_grid_xHII}
\end{figure}

We have found that the simulated 2D CCF is insensitive to whether the ionizing sources in our models are isotropic or anisotropic. One potential concern is the sensitivity of this conclusion to RT cell resolution and/or ray tracing angular resolution. We address this concern in Appendix~\ref{app:resolution}.  In summary, we have run a higher-resolution $40\,h^{-1}\,\mathrm{cMpc}$ box with $400^3$ RT cells, as well as simulations at different \textsc{HealPix} levels ($\ell = 0$, $1$, and $2$) in our $200\,h^{-1}\,\mathrm{cMpc}$ box. In all test runs, the 2D CCFs of the isotropic and anisotropic models are similar. These tests suggest that the similarity is a physical result (and not a numerical issue), the origin of which we now explore. 

\subsection{IGM structure}
\label{sec:IGM_structure}

\begin{figure}[tbp]
    \centering
    \includegraphics[width=1.0\textwidth]{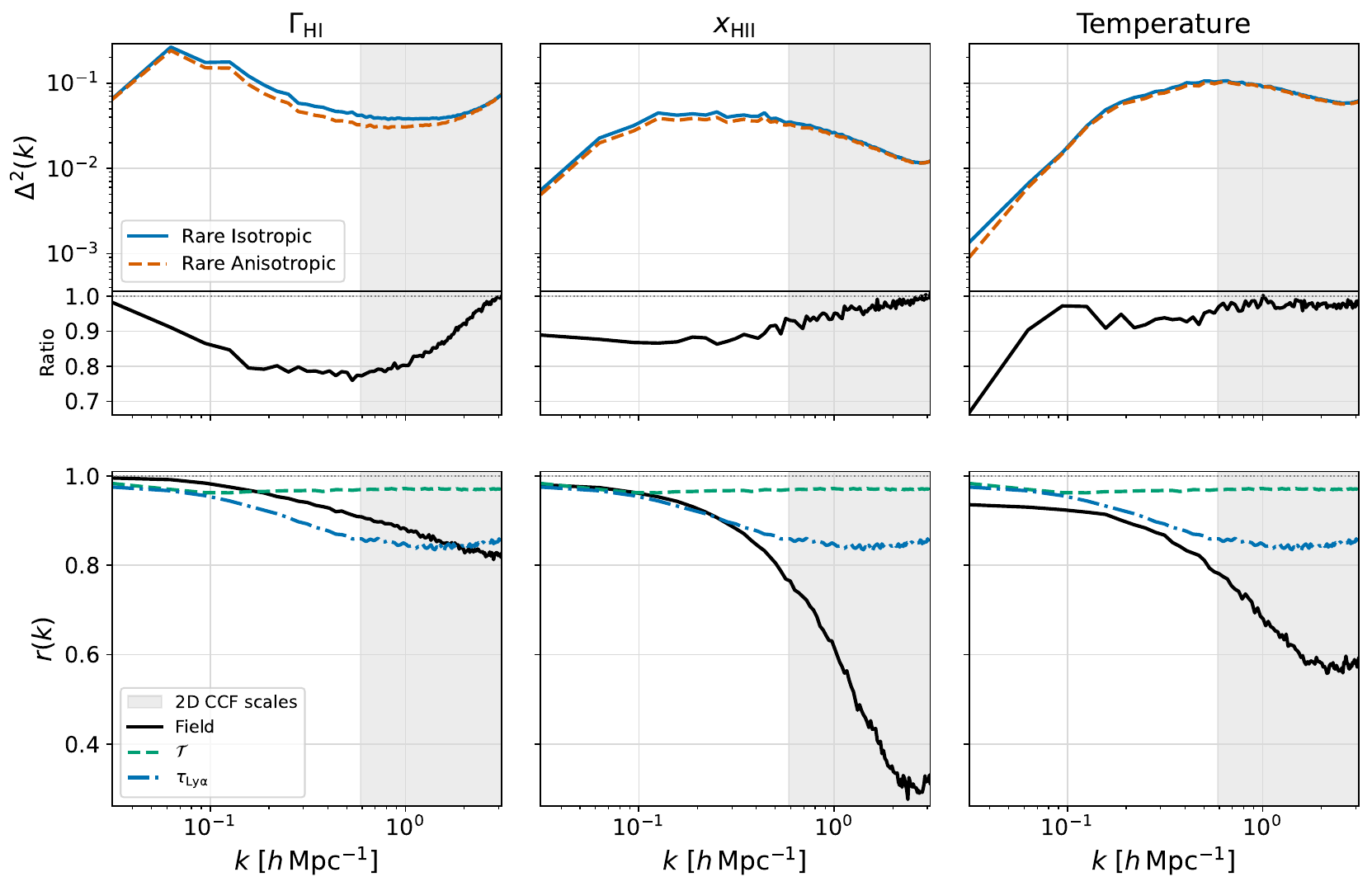}
    \caption{Statistical comparison between the \textsc{Rare Isotropic} and \textsc{Rare Anisotropic} models.  The left, middle, and right panels correspond to the hydrogen photoionization rate ($\Gamma_\mathrm{HI}$), ionized fraction ($x_\mathrm{HII}$), and temperature fields at $z=5.6$.  \textbf{Top row:} Spherically-averaged dimensionless 3D power spectra, $\Delta^2(k) = k^3 P(k) / 2 \pi^2$. The lower sub-panels show the ratio of the anisotropic to isotropic models. \textbf{Bottom row:} 1D cross-correlation coefficient,  $r(k)$, along skewers through the anisotropic and isotropic models.  The black solid curves show $r(k)$ for each field. For reference, the green dashed and blue dash-dotted curves show $r(k)$ for the Ly$\alpha$ forest flux ($\mathcal{T}$) and optical depth ($\tau_{\rm Ly\alpha}$), respectively.  Note that the $r(k)$ for $\mathcal{T}$ and $\tau_{\rm Ly\alpha}$ are repeated in each of the bottom panels for comparison. In all panels, the gray shading marks the galaxy/forest separation scales probed by the 2D CCF measurement of \cite{zhu2025galaxyunderdensitieshostclearest}.}
    \label{fig:r_k_zccf}
\end{figure}

The aim of this section is to develop an intuitive explanation for why we find the 2D CCF to be so similar between our isotropic and anisotropic runs.  To this end, we examine physical properties of the IGM in our simulations.

The left and middle panels of Figure~\ref{fig:slice_grid_xHII} visualize 2D slices of the ionized hydrogen fraction ($x_\mathrm{HII}$), photoionization rate ($\log_{10}\Gamma_\mathrm{HI}$), and temperature ($T$) at $z=5.79$ in our \textsc{Rare Isotropic} and \textsc{Rare Anisotropic} models, respectively. The slices are one RT cell thick ($1~h^{-1}$ cMpc). The right-hand panel displays the difference between the two maps. The IGM is mostly ionized in the redshift window over which the 2D CCF is measured (global $x_\mathrm{HII} \gtrsim 90~\%$).  At these epochs, the neutral islands, $\Gamma_\mathrm{HI}$ and $T$ maps are broadly similar, although some differences can be seen by eye.  We caution that the \textsc{Rare Anisotropic} run has a $\sim2\%$ higher mean forest transmission relative to the \textsc{Rare Isotropic} run, so the comparison is not quite at fixed transmission.  We attribute the lack of local signatures of anisotropy in the maps to a filament averaging effect.   The mean free path of ionizing photons is measured to be $\approx 15~h^{-1}$cMpc at $z=5.65$ \cite{Zhu2023}. Within a sphere of this radius, there are, on average, $\sim 255$ ionizing sources with $M_{\rm UV} < -18$ (the magnitude cutoff of both models in Figure \ref{fig:r_k_zccf}).  These sources reside within filaments of varying directions, washing out the coherent anisotropic emissions of individual filaments.  One can see this by visualizing a $\sim 15~h^{-1}$cMpc circle in the top panel of Figure \ref{fig:method_illustrations}, and noting that many different filament directions are enclosed by the circle. 

Figure~\ref{fig:r_k_zccf} examines the differences on a statistical level at $z=5.6$.  The top row shows the dimensionless power spectrum, $\Delta^2(k) \equiv k^3 P(k) / 2\pi^2$ of $\Gamma_\mathrm{HI}$, $T$, and $x_\mathrm{HII}$. In all panels, the gray shading marks the scales probed by the 2D CCF measurement of \cite{zhu2025galaxyunderdensitieshostclearest}. We find that the $\Gamma_\mathrm{HI}$ and $x_\mathrm{HII}$ power in the \textsc{Rare Anisotropic} run is modestly suppressed ($10-20~\%$) relative to the \textsc{Rare Isotropic} run on most scales. Much of this suppression owes to the anisotropic run having a slightly lower neutral fraction at $z=5.6$ compared to the isotropic run; in the former, void regions receive, on average, a higher ionizing intensity (radiation along dense directions is suppressed and total intensity per source is conserved).  The temperature power shows suppression primarily at the largest scales, with the ratio reaching unity by $k \gtrsim 0.1\, h\,\mathrm{Mpc}^{-1}$.  To quantify the morphological differences between the isotropic and anisotropic runs, we calculate the 1D cross-correlation coefficient across all 4,000 sightlines, $r(k) = \Delta^2_\mathrm{cross}(k)/\sqrt{\Delta^2_\mathrm{iso}(k)\, \Delta^2_\mathrm{aniso}(k)}$. We note that the underlying density and velocity fields are the same between the isotropic and anisotropic runs.  This 1D cross-correlation is displayed for $\Gamma_\mathrm{HI}$, $T$, and $x_\mathrm{HII}$ in the bottom row of Figure \ref{fig:r_k_zccf}.\footnote{Although not shown, we found similar trends in the 3D spherically-averaged cross-correlation coefficient.} The $r(k)$ of $\Gamma_\mathrm{HI}$, $T$, and $x_\mathrm{HII}$ fall to $\approx 85\%$, $60\%$, and $40\%$ at the scales probed by the 2D CCF.  Each field contributes to the Ly$\alpha$ forest optical depth: $\Gamma_\mathrm{HI}$ and $T$ enter the calculation of the neutral hydrogen density, while $x_\mathrm{HII}$ designates which IGM regions are treated as fully neutral. To show how this propagates into the 2D CCF, we also plot the cross-correlation coefficients for the Ly$\alpha$ optical depth, $\tau_{\rm Ly\alpha}$, and transmission, $\mathcal{T}$, in all three bottom panels (these two curves are the same across the panels). The $r(k)$ for $\tau_{\rm Ly \alpha}$ traces that of $x_{\rm HII}$ and $T$ on larger scales, while deviations in $\Gamma_{\rm HI}$ dominate on the smaller scales relevant for the 2D CCF measurement. However, the $r(k)$ for $\mathcal{T}$ is close to unity, indicating that the forest transmission is highly correlated between the isotropic and anisotropic runs. This is a result of the exponential mapping: $\mathcal{T} = e^{-\tau_{\rm Ly \alpha}}$; a fixed difference in $\tau_{\rm Ly \alpha}$ corresponds to a much smaller absolute difference in $\mathcal{T}$ wherever $\tau_{\rm Ly \alpha}$ is large. The high degree of correlation in $\mathcal{T}$ explains why the isotropic and anisotropic runs appear indistinguishable in the 2D CCF.

\subsection{On the Rarity of the Enhanced-Transmission Feature in Zhu et al. (2026)}
\label{sec:band_rarity}

To assess the rarity of the enhanced-transmission feature in their measured 2D CCF, \cite{zhu2025galaxyunderdensitieshostclearest} generated 10,000 mock realizations of the 2D CCF from the reionization model of \cite{Gangolli2024}. From these realizations they constructed a significance map (eq. \ref{eq:significance}) for the observed 2D CCF.  The maximum significance occurs at $(\Delta r, \Delta d) \approx (0.8,0.6)\,\lambda_{\rm mfp}$, with a value of $\approx 2.5 \sigma$, placing the observed pixel in the 98.4th percentile.  Based on this result, \cite{zhu2025galaxyunderdensitieshostclearest} argued that the observed 2D CCF is in tension with the model.  They suggested that the simulation's lack of anisotropic ionizing emission might be responsible for the disagreement.  In this section we aim to better quantify the level of agreement between the measured 2D CCF and our models.

\begin{table}[t]
\centering
\small
\setlength{\tabcolsep}{6pt}
\begin{tabular}{l ccc}
\hline
 & \textsc{Fiducial Isotropic} & \textsc{Rare Isotropic} & \textsc{Rare Anisotropic} \\
 & $\mathcal{S}=0.75\,\sigma$ & $\mathcal{S}=0.92\,\sigma$ & $\mathcal{S}=1.06\,\sigma$ \\
$\Delta r/\lambda_{\rm mfp}$ row & & & \\
\hline
1 & 4.7 & 4.0 & 3.2 \\
2 & 5.2 & 3.0 & 2.3 \\
3 & 5.3 & 3.9 & 2.5 \\
4 & 5.9 & 3.4 & 2.0 \\
5 & 4.4 & 2.5 & 2.4 \\
\textbf{6} & \textbf{3.5} & \textbf{2.9} & \textbf{2.2} \\
7 & 2.4 & 1.2 & 1.2 \\
\hline
Any row (\%) & 24.1 & 17.6 & 13.5 \\
\hline
\end{tabular}
\caption{Percentage of 10,000 mock sightline pairs whose stacked 2D CCFs display $\ge 4$ consecutive pixels with significance $\geq \mathcal{S}$ (given at the header of each model).  Each row corresponds to a different row of fixed $\Delta r/\lambda_{\rm mfp}$ in the 2D CCF. Row 6, marked in bold font, contains the enhanced-transmission feature identified by \cite{zhu2025galaxyunderdensitieshostclearest} and highlighted in Figure \ref{fig:2dccf_observed}. The main results are shown at the bottom of the table, which lists the percentage of mock 2D CCF realizations containing at least one $\ge 4$-pixel transmission feature in any row.  We conclude that such features are not rare in our models, and their frequency is not enhanced in models that include anisotropic ionizing sources.}
\label{tab:band_rarity}
\end{table}

To this end we ask how often a pair of sightlines with galaxy counts similar to those of the J359 and J1306 fields (which have 22 and 23 galaxies, respectively) produces a $\ge 4$-pixel-long enhanced-transmission feature like the one highlighted in Figure \ref{fig:2dccf_observed}. Our samples are constructed with the \textsc{Lightcone} Method, which provides more detailed forward modeling than the \textsc{Zhu et al. (2026)} Method. Each sightline has $\tau_\mathrm{eff}^{50}\in[2.42,2.92]$ centered at $z\approx5.7$.  Here, we condition on each sightline having 23 galaxies by selecting the 23 brightest sources within the field mask.\footnote{In Section~\ref{sec:mock_realizations_results}, $M_\mathrm{UV}$ was calibrated to yield an average of 22.5 galaxies per sightline across the entire sample, so the total number of galaxies per sightline varied.}  We then generate 10,000 mock realizations of the 2D CCF. We select realizations from this sample using a criterion that identifies $\ge4$ consecutive pixels of enhanced transmission in any row of the 2D CCF. Using our 10,000 mock realizations, we calculate the significance at each of the pixels within the enhanced-transmission feature of the {\it observed} 2D CCF, i.e. pixels within the cyan/dashed rectangle in Figure~\ref{fig:2dccf_observed}. We use the minimum significance out of these four pixels as our transmission threshold, which we denote with $\mathcal{S}$. Finally, we count how many mock 2D CCFs within our sample have $\ge 4$ consecutive pixels with significances greater than or equal to $\mathcal{S}$.

Table~\ref{tab:band_rarity} lists the percentages out of 10,000 mock sightline pairs whose 2D CCF contains $\ge 4$ consecutive pixels with significance above $\mathcal{S}$. Each row in the table corresponds to a row in the 2D CCF. We find that each row produces the 4+ pixels of enhanced transmission at a rate of $\sim1$--$6~\%$ across the models. The main results, however, are given at the bottom of the table. There, we give the percentages of sightline pairs that produce the 4+ pixel feature in at least one $\Delta r/\lambda_{\rm mfp}$ row. We find that such a feature occurs in $\sim14$ to $24\%$ of our mock 2D CCF realizations. We conclude that this feature is not rare in our models. Moreover, we find that such features occur more frequently in our \textsc{Fiducial Isotropic} model than in our \textsc{Rare Isotropic} and \textsc{Rare Anisotropic} models.  Hence, we conclude that rare and/or anisotropic sources are not required to account for the feature, contrary to the suggestion of \cite{zhu2025galaxyunderdensitieshostclearest}. 

\section{The effect of low galaxy counts on the 2D CCF}
\label{sec:origin}

In this section, we discuss another important effect for understanding the structure of the 2D CCF measured by \cite{zhu2025galaxyunderdensitieshostclearest}: the effect of sparse galaxy sampling.  As we will see, low-number statistics plays an important role in the interpretation of the enhanced-transmission feature seen in their 2D CCF. 

\begin{table}
        \centering
        \begin{tabular}{c c c c c}
            \hline
            Row & $\Delta r$ range ($\lambda_\mathrm{mfp}$) & $N_\mathrm{gal}$ (J359) & $N_\mathrm{gal}$ (J1306) & $N_\mathrm{gal}$ (combined) \\
            \hline
            1 & 0.00 -- 0.14 & 1 & 0 & 1 \\
            2 & 0.14 -- 0.29 & 2 & 3 & 5 \\
            3 & 0.29 -- 0.43 & 2 & 5 & 7 \\
            4 & 0.43 -- 0.57 & 9 & 7 & 16 \\
            5 & 0.57 -- 0.71 & 5 & 5 & 10 \\
            {\bf 6} & {\bf 0.71 -- 0.86} & {\bf 1} & {\bf 2} & {\bf 3} \\
            7 & 0.86 -- 1.00 & 2 & 1 & 3 \\
            \hline
        \end{tabular}
        \caption{Number of galaxies contributing to each transverse separation ($\Delta r$) row of the 2D CCF measurement of \cite{zhu2025galaxyunderdensitieshostclearest}.  The 3rd and 4th columns show counts separately for the J359 and J1306 sightlines, respectively, while the 5th column shows the combined count. Row 6 is marked in bold because it corresponds to the anisotropic signal identified by Ref.~\cite{zhu2025galaxyunderdensitieshostclearest}, i.e., the row of enhanced transmission spanning 4 pixels (highlighted with the cyan-dashed rectangle in Figure \ref{fig:2dccf_observed}).  Note that the original binning in \cite{zhu2025galaxyunderdensitieshostclearest} is slightly different because they adopted $h=0.7$ (we use $h=0.68$). }
        \label{tab:observed_counts}
\end{table}

\begin{figure}[tbp]
    \centering
    \includegraphics[width=0.9\textwidth]{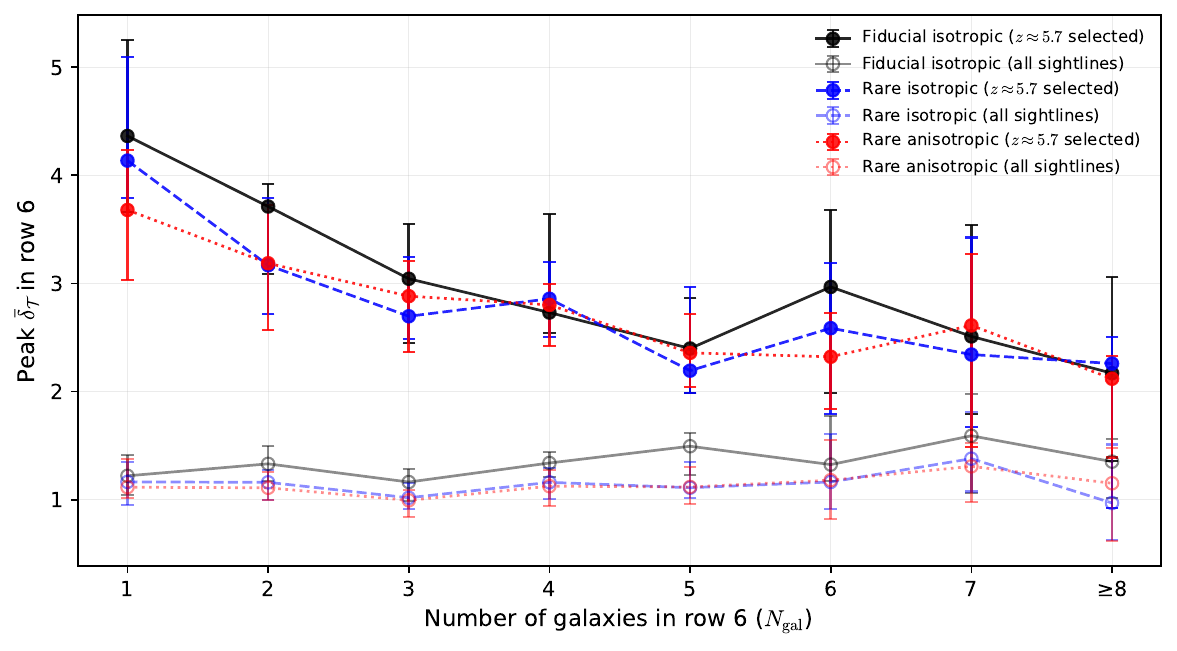}
    \caption{The effect of low galaxy counts on the 2D CCF calculated from a single forest sightline. The data points show the median peak $\bar{\delta}_{\mathcal{T}}$ value within row 6 of the 2D CCF while the error bars represent 95$\%$ confidence intervals on the median from 1,000 bootstrap resamples. The horizontal axis gives the number of galaxies in row 6, $N_\mathrm{gal}$. Open points correspond to all 4,000 sightlines, while filled points correspond to the $\approx 400$ sightlines selected with $\tau_\mathrm{eff}^{50}(z=5.7)\in[2.42,2.92]$ to mimic the selection of J359 and J1306.  The selection of sightlines with $\tau_\mathrm{eff}^{50}(z=5.7)\in[2.42,2.92]$ produces systematically higher peak $\bar{\delta}_{\mathcal{T}}$ in this row compared to the full sample because galaxies binned there are restricted to $z\gtrsim 5.5$ (see discussion of this binning effect in \S \ref{sec:mock_realizations_results}).  Additionally, lower galaxy counts in the selected lightcones create higher peak $\bar{\delta}_{\mathcal{T}}$ due to noise.}
    \label{fig:combined_mechanism}
\end{figure}

 Table \ref{tab:observed_counts} provides the [O \textsc{iii}] emitter count for each row of fixed $\Delta r /\lambda_{\rm mfp}$ in the 2D CCF measurement of \cite{zhu2025galaxyunderdensitieshostclearest}. The counts are also visualized in Figure \ref{fig:quasar_spectra}.  The key point is that the enhanced-transmission feature originates from row 6, which contains only three galaxies in total (one from J359 and two from J1306).\footnote{The original binning in \cite{zhu2025galaxyunderdensitieshostclearest} is slightly different owing to a difference in the dimensionless Hubble parameter and the proximity of some galaxies to the bin boundaries.  We adopt $h=0.68$, while Ref. \cite{zhu2025galaxyunderdensitieshostclearest} adopted $h=0.7$.  In their original binning, row 6 contained 4 (rather than 3) galaxies.\label{fn:binning}}  We use forest lightcones from our models with $\tau_\mathrm{eff}^{50}(z=5.7)\in[2.42,2.92]$ to demonstrate the sensitivity of the 2D CCF to low galaxy counts.  We measure the maximum value of $\bar{\delta}_{\mathcal{T}}$ in row 6 of the 2D CCF {\it from a single sightline} as a function of the number of galaxies in that row $(N_\mathrm{gal})$. In this calculation, the total number of galaxies per sightline is fixed at 23 to match the galaxy counts in the J359 and J1306 fields from \cite{zhu2025galaxyunderdensitieshostclearest}. The data points in Figure~\ref{fig:combined_mechanism} show the median peak $\bar{\delta}_{\mathcal{T}}$ as a function of $N_\mathrm{gal}$. The error bars show the 95$\%$ confidence intervals on the median obtained from 1,000 bootstrap resamples. We find that selecting lightcones with $\tau_\mathrm{eff}^{50}(z=5.7)\in[2.42,2.92]$ (filled points) produces higher peaks in row 6 than the full population of lightcones (open points), and that rows with low $N_\mathrm{gal}$ systematically produce higher peak $\bar{\delta}_{\mathcal{T}}$ values compared to rows with more galaxies. Two effects elevate $\bar{\delta}_{\mathcal{T}}$ in this row. First, as discussed in \S \ref{sec:mock_realizations_results}, galaxies in row 6 are restricted to $z\gtrsim5.5$, near the redshifts where the sightlines are selected to be highly transmissive. Second, when a row contains few galaxies, it is subject to large fluctuations due to noise.  By contrast, when a row contains many galaxies, a large transmission value from a single galaxy gets averaged out by the contributions from other galaxies in that row. Ref. \cite{zhu2025galaxyunderdensitieshostclearest} used the maximum significance pixel of their measured 2D CCF to quantify compatibility with simulation results. However, this pixel (and its entire row) contains just 3 galaxies between the two sightlines (4 galaxies in the original binning of \cite{zhu2025galaxyunderdensitieshostclearest} -- see footnote \ref{fn:binning}), so it is subject to large fluctuations.  We therefore caution against drawing conclusions from pixels in this row of the 2D CCF. 

\begin{figure}[tbp]
    \centering
    \includegraphics[width=1.0\textwidth]{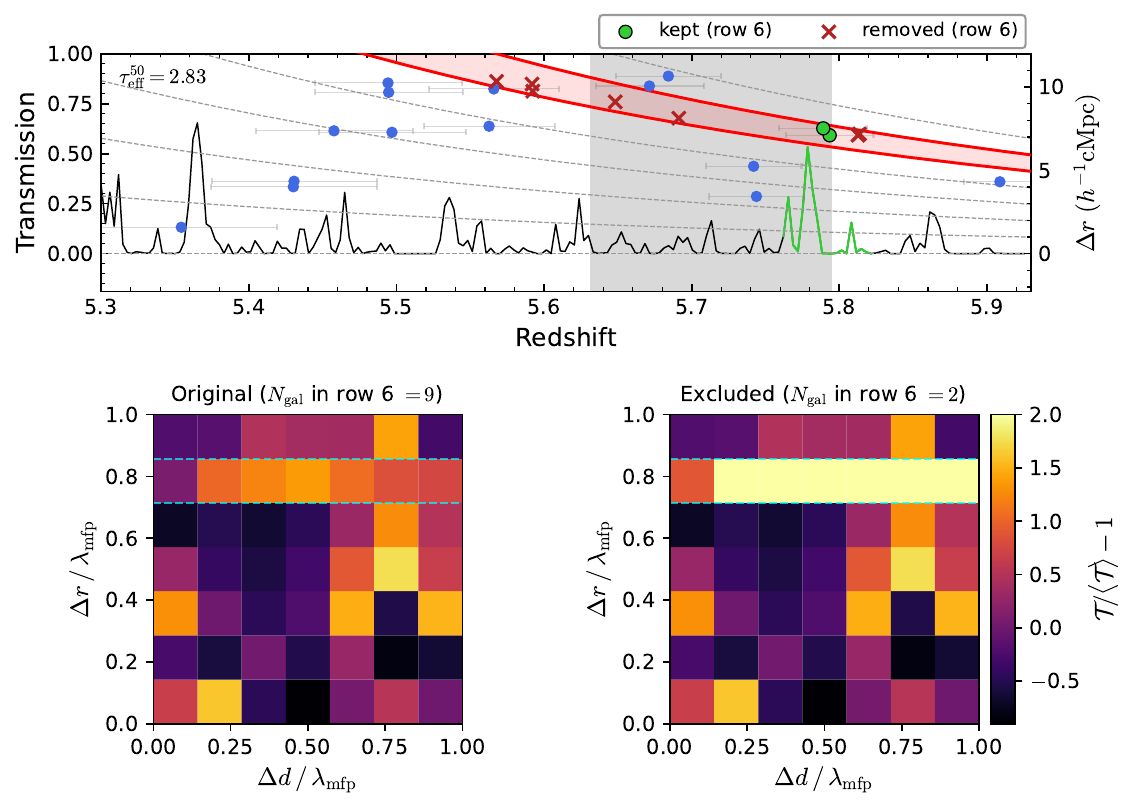}
    \caption{Illustration of the effects of low galaxy counts on the 2D CCF of a single forest sightline. We start with an example sightline from the \textsc{Fiducial Isotropic} model in which row 6 of the 2D CCF contains nine galaxies.  The gray band marks the $50\,h^{-1}\mathrm{cMpc}$ window over which $\tau_\mathrm{eff}^{50}(z=5.7)=2.83$.  The bottom left panel shows the initial 2D CCF.  We then remove all but two galaxies that reside close to transmission spikes in the forest sightline.  Blue and green circles denote galaxies that are kept, while the red X's denote galaxies removed from row 6.  This situation of having only 2 galaxies that happen to reside close to transmission spikes is qualitatively similar to the geometries seen in J359 and J1306 (see Fig. \ref{fig:quasar_spectra}).  The resulting 2D CCF is shown in the bottom right panel. }
    \label{fig:ablation}
\end{figure}

\begin{figure}[tbp]
    \centering
    \includegraphics[width=1.0\textwidth]{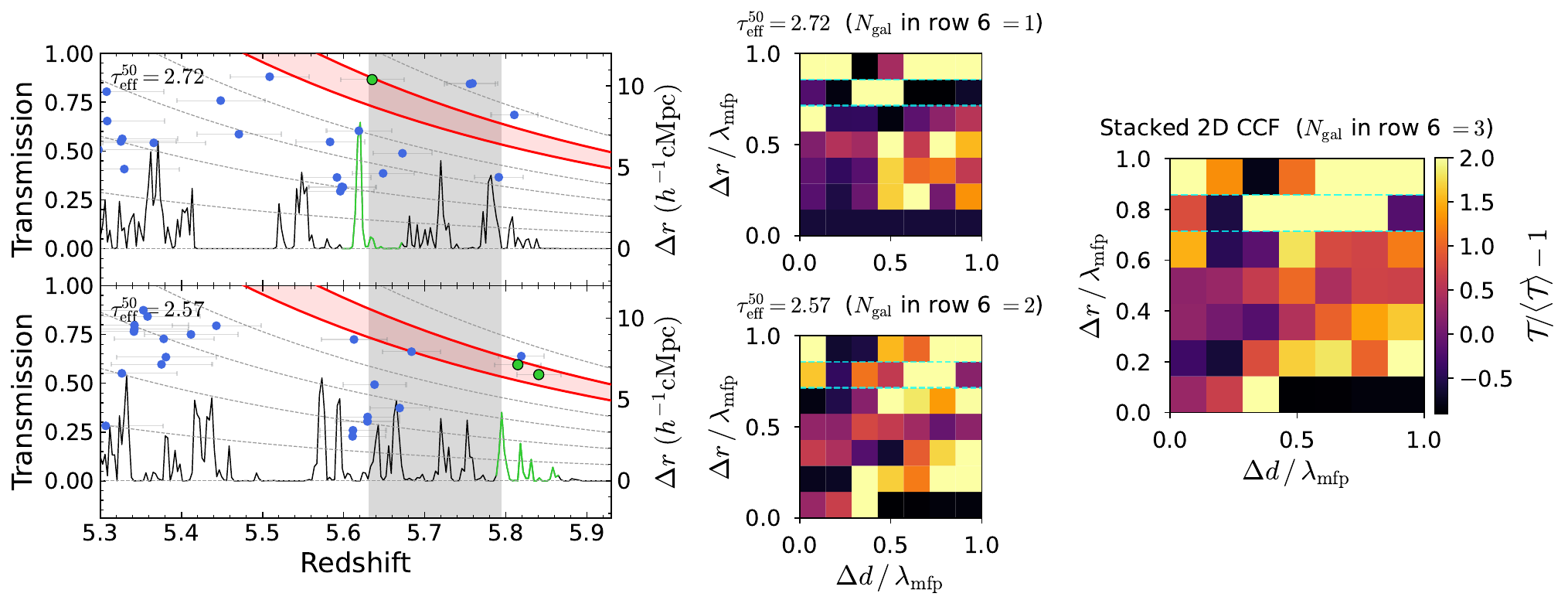}
    \caption{Example pair of mock sightlines that produce a 2D CCF qualitatively similar to the one measured from J359 and J1306 by \cite{zhu2025galaxyunderdensitieshostclearest}. \textbf{Left:} Two sightlines from our \textsc{Fiducial Isotropic} model with 1 and 2 galaxies within row 6 (shaded). The top and bottom sightlines are both highly transmissive at $z\sim 5.7$, with $\tau^{50}_{\rm eff}(z=5.7)$ = 2.72 and 2.57, respectively.  \textbf{Middle:} Individual 2D CCFs of the corresponding sightlines. \textbf{Right}: 2D CCF constructed by combining the galaxy--pixel pairs of both sightlines. Cyan-dashed lines in the 2D CCFs trace row 6. A combination of sightline selection, galaxy binning, and noise produces an enhanced-transmission feature at $\Delta r/\lambda_{\rm mfp}\gtrsim 0.8$, similar to the one observed by \cite{zhu2025galaxyunderdensitieshostclearest}.}
    \label{fig:pair_construction}
\end{figure}

Figure \ref{fig:ablation} further illustrates how low galaxy numbers can exaggerate the apparent discrepancy between a 2D CCF measurement and simulations. There we take a simulated sightline from our \textsc{Fiducial Isotropic} model with a relatively large number of galaxies in the $\Delta r = [0.71, 0.86]\,\lambda_\mathrm{mfp}$ row and demonstrate what happens to the 2D CCF when the number of galaxies is reduced to two.  Specifically, this is an example for which the two remaining galaxies lie close to a highly transmissive Ly$\alpha$ forest segment, qualitatively similar to the geometries in both J359 and J1306 (see Fig. \ref{fig:quasar_spectra}).  The top panel shows the mock Ly$\alpha$ forest spectrum.  The circles and x's show the original galaxies in the sightline.  The bottom left panel shows the 2D CCF calculated from the original galaxy sample.  The galaxies marked with x's in row 6 (shaded) are then removed, leaving only two galaxies remaining in that row.  The bottom right panel shows the resulting 2D CCF, which now has a feature that is qualitatively similar to the 4-pixel-long feature in the measured 2D CCF (cf. Fig. \ref{fig:2dccf_observed}).

These exercises demonstrate the conditions leading to the enhanced-transmission feature noted in \cite{zhu2025galaxyunderdensitieshostclearest}.  First, there must be a long segment of high transmission in the $z\sim 5.7$ Ly$\alpha$ forest.  This can arise under a variety of physical conditions, as pointed out in Ref.~\cite{Gangolli2024}.  In the case where the $z\sim 5.7$ forest intersects a strong galaxy under-density (as in J359 and J1306), the transmission likely comes from rarefied, hot, recently reionized gas adjacent to the neutral islands in the void. Alternatively, if the forest segment intersects an over-density, the transmission likely comes from the elevated local ionizing radiation background.  Lastly, in less extreme environments, high transmission can be driven by some interplay between density, ionizing intensity, and temperature fluctuations. The second main ingredient to produce the prominent feature is a small number of galaxies that happen to reside relatively close to the forest transmission spikes, which generate large fluctuations in the 2D CCF.   Figure \ref{fig:pair_construction} ties these effects together by showing an example pair of sightlines from our sample that yields, without any modification, a 2D CCF qualitatively consistent with the measurement of \cite{zhu2025galaxyunderdensitieshostclearest}. The two sightlines, shown in the left panel of Figure~\ref{fig:pair_construction}, have $\tau_\mathrm{eff}^{50}(z=5.7)=2.72$ and $2.57$, and contain 1 and 2 galaxies in row 6 of the 2D CCF, respectively. Like the J359 and J1306 sightlines, neither one individually reproduces the  4-pixel transmission feature in row 6.  Rather, the 2D CCF in this row (and others) is noisy due to the low galaxy counts.   When the galaxy-pixel pairs for these two noisy 2D CCFs are stacked, a long transmission feature similar to the one highlighted in Figure \ref{fig:2dccf_observed} emerges.   We find similar examples in the \textsc{Rare Isotropic} and \textsc{Rare Anisotropic} models as well.  

The central conclusion of this work is that the prominent transmission feature in the 2D CCF of Ref. \cite{zhu2025galaxyunderdensitieshostclearest} results from a combination of sightline selection, galaxy binning, and noise.  It does not constitute compelling evidence for anisotropic ionizing geometries, as argued by them. Deeper surveys and/or more sightlines are needed to robustly measure and interpret the 2D CCF.  

\section{Conclusion}
\label{sec:conclusion}

JWST's ability to map the high-$z$ galaxy population using their [O \textsc{iii}] emission lines has opened a new observational window into reionization. Recent and ongoing surveys have begun to connect reionization-era galaxies to the nearby Ly$\alpha$ transmission of the IGM, providing first insights into how these galaxies and their cosmological environments shaped each other. Ref. \cite{zhu2025galaxyunderdensitieshostclearest} reported the first measurement of the galaxy/forest 2D CCF using an [O \textsc{iii}] survey around two of the most transmissive $z\sim 5.7$ forest sightlines known: J359 and J1306. Their 2D CCF exhibits an elongated transmission feature corresponding to galaxies at a fixed transverse separation from the quasar sightline of $\Delta r/\lambda_{\rm mfp} \approx 0.8$. We have used new models based on radiative transfer simulations of reionization to examine the origin of this feature in detail.   Our main results are summarized as follows:

\begin{itemize}

    \item  In mock surveys with galaxy counts and $\tau^{50}_{\rm eff}(z=5.7)$ similar to those in \cite{zhu2025galaxyunderdensitieshostclearest}, we found that the 2D CCF is broadly insensitive to the clustering of ionizing sources and to whether ionizing emissions are isotropic or anisotropic (as implemented here). The latter is true even in models where reionization is driven by relatively rare, bright galaxies with rest-frame UV magnitudes $M_{\rm UV} < -18$.  In our anisotropic model, we argue that anisotropies in the ionization geometries are averaged out. The mean free path of ionizing photons is measured to be $\approx 15~h^{-1}$cMpc at $z=5.65$ \cite{Zhu2023}. Within a sphere of this radius, there are many filamentary structures of varying directions, which results in the averaging out of coherent anisotropic emissions from individual filaments. This conclusion is within the context of galaxy-driven models of reionization.  Source anisotropy could become more important in models where AGN make a large contribution to the ionizing radiation background at $z>5$, although we have not tested such scenarios here. 

    \item We showed that an enhanced transmission feature at $\Delta r / \lambda_{\rm mfp} \sim 1$ arises naturally when mock surveys are modeled in greater detail than in \cite{zhu2025galaxyunderdensitieshostclearest}. In our \textsc{Lightcone} Method, forest sightlines evolve in redshift and are selected to be highly transmissive at $z\approx5.7$ like J359 and J1306. Due to the relatively small field of view of the JWST survey and the evolving $\lambda_{\rm mfp}$, galaxies in the $\Delta r / \lambda_{\rm mfp} \gtrsim 0.8$ rows of the 2D CCF can only lie at $z\gtrsim5.5$, the redshifts where sightlines are selected to be highly transmissive. The original modeling method of \cite{zhu2025galaxyunderdensitieshostclearest} did not capture this effect, which led them to conclude that their 2D CCF measurement was in tension with existing models.  
       
    \item  We quantified how frequently the transmission feature occurs in our simulated 2D CCFs.  Specifically, we calculated the probability of finding $\ge4$ consecutive pixels in a single row of the 2D CCF with transmission enhancements similar to those in the observed feature. In our \textsc{Fiducial Isotropic} model, we found that these features occur in 24\% of all mock sightline pairs with galaxy counts and $\tau_{\rm eff}^{50}$ values similar to those of J359 and J1306. These probabilities are reduced to 18\% and 14\% in our \textsc{Rare Isotropic} and \textsc{Rare Anisotropic} models, respectively.  We conclude that features like the one observed by \cite{zhu2025galaxyunderdensitieshostclearest} are not rare in current late reionization models.  
    
    \item We argued that the feature is further indicative of noise in the 2D CCF from low sightline and galaxy counts. In the survey of \cite{zhu2025galaxyunderdensitieshostclearest}, the row of the observed 2D CCF exhibiting the feature (row 6) contains only 3 [O \textsc{iii}] emitters total, i.e., 1--2 sources per sightline. We used our simulations to show how features qualitatively similar to the one found in  \cite{zhu2025galaxyunderdensitieshostclearest} can arise from under-sampling the galaxy-forest separations around highly transmissive forest segments.

\end{itemize}

Based on these results, we conclude that the feature likely arises from a combination of sightline selection, galaxy binning, and noise. We do not find evidence in the 2D CCF for anisotropic ionizing geometries.  More sightlines spanning a wider range of forest opacities and/or deeper surveys that better sample the galaxy population are required to characterize and interpret the 2D CCF.  Our results also highlight the importance of detailed forward-modeling when interpreting the galaxy/Ly$\alpha$ forest CCF.  Of course, the 2D CCF remains a promising probe of reionization and the galaxy/IGM connection. Future modeling work should determine the best survey and analysis strategies for extracting information from this new and potentially informative statistic. 

\acknowledgments

The authors thank Hy Trac for providing access to his cosmological hydrodynamics and N-body codes, and Ryan Endsley for providing a script to implement his [O \textsc{iii}] emitter model, which we used as a consistency test in \S \ref{sec:mock_realizations}. ML used Claude Opus 5.5 to aid the coding of the \textsc{Lightcone} Method and plotting scripts. ML checked these codes and takes full responsibility for them. All scientific analysis/interpretation, manuscript text, results, and conclusions are the authors’ own. AD acknowledges support from grant NSF AST-2045600. Computations were run using computational resources distributed under NSF ACCESS allocations TG-PHYS210041 and TG-PHY240332.  CC acknowledges the Kavli Institute for Cosmology at Cambridge and the Beus Center for Cosmic Foundations at Arizona State University.  GDB and YZ acknowledge support from JWST Program 4092. Support for program \#4092 was provided by NASA through a grant from the Space Telescope Science Institute, which is operated by the Association of Universities for Research in Astronomy, Inc., under NASA contract NAS5-03127.

\appendix

\section{Resolution Tests}
\label{app:resolution}

In \S \ref{sec:mock_realizations_results}, we found little difference between the 2D CCFs in the \textsc{Rare Isotropic} and \textsc{Rare Anisotropic} models.  Here we address the question of whether this result is robust to the spatial and angular resolutions of our radiative transfer simulations.  To test the effect of RT cell size, we use a higher-resolution simulation previously run by \cite{2025JCAP...01..066W}.  The simulation was run in postprocessing on a hydrodynamics simulation (again run with the code of \cite{Trac2004-ra}) with $L_{\rm box} = 40\,h^{-1}\mathrm{cMpc}$ and $2\times 400^3$ dark matter and gas resolution elements.  The RT was performed on a uniform grid with $N=400^3$ RT cells. The RT cell size, $\Delta x_\mathrm{cell} = 0.1\,h^{-1}\mathrm{cMpc}$, is one-tenth of that in our production runs.  Our production runs adopt \textsc{HealPix} level $\ell=1$.  To save computational resources, we adopted $\ell=0$ for this test. We will test the robustness to the \textsc{Healpix} level in a separate test below. As in our production runs, the sources in the simulation are abundance matched to observed rest-frame UV luminosity functions.  We assign filament directions in the same way as described in \S \ref{sec:methodology}.  We have run both an \textsc{Isotropic} and \textsc{Anisotropic} model for comparison.  The global ionizing emissivities of these higher-resolution simulations are not calibrated to the mean flux of Ref.~\cite{Bosman_2022}; we use them only to compare isotropic and anisotropic emission models under identical conditions.  

\begin{figure}[t]
    \centering
    \includegraphics[width=0.65\textwidth]{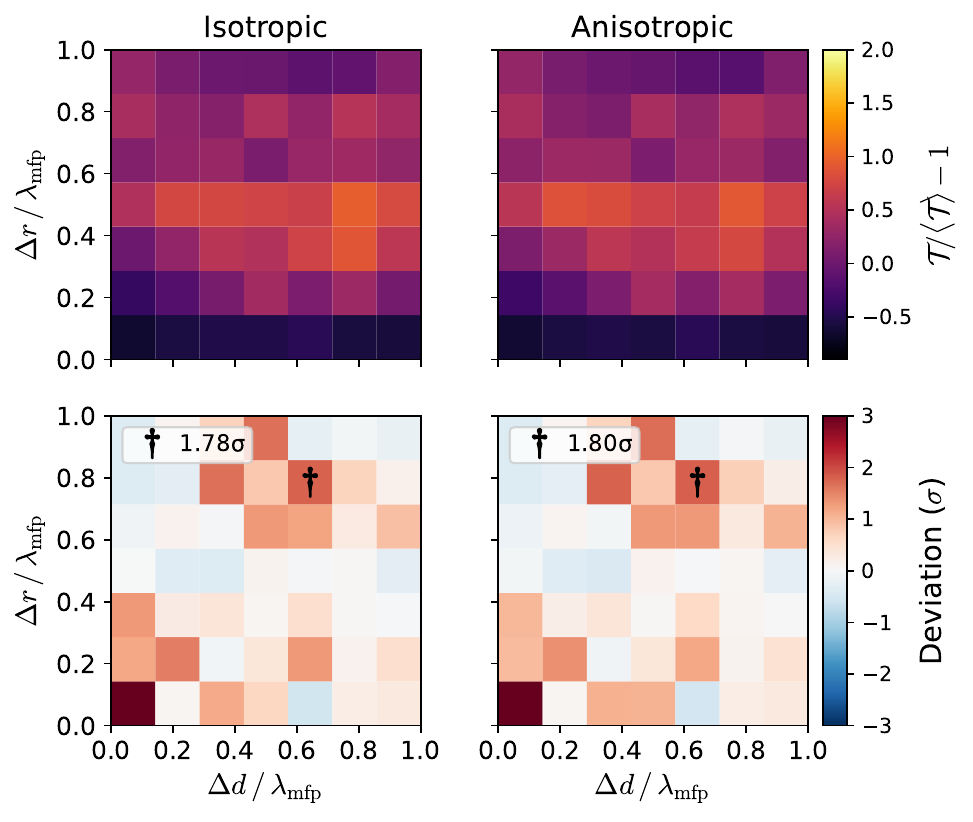}
    \caption{Testing the similarity of the 2D CCFs from our isotropic and anisotropic source models in a higher resolution RT simulation. These results are from a simulation with $L_{\rm box}=40\,h^{-1}$cMpc and $N=400^3$ RT cells. The grid cell length, $\Delta x_\mathrm{cell}=0.1\,h^{-1}$cMpc, is one tenth that of our production runs.  For this test, the 2D CCFs are computed using the \textsc{Zhu et~al.\ (2026)} Method. The isotropic and anisotropic models produce broadly similar 2D CCFs, indicating that the similarity holds at higher resolution.}
    \label{fig:L40_results}
\end{figure}

Analogously to our analysis of the production runs, we trace skewers of length $40\,h^{-1}\mathrm{cMpc}$ from random starting locations and in random directions.  Here, we adjust the $M_\mathrm{UV}$ cutoff so that there are $\approx 4.5$ galaxies per sightline on average, matching the number density of [O~\textsc{iii}] emitters around J1306 and J359. These skewers are too short to construct the light cones of the \textsc{Lightcone} Method, so we instead generate 10,000 mock realizations following the \textsc{Zhu et~al.\ (2026)} Method (Section~\ref{sec:mock_realizations}).  This suffices for our main purpose in this section, which is to compare the 2D CCFs between our isotropic and anisotropic source models at higher RT resolution. The left and right columns of Figure~\ref{fig:L40_results} compare the \textsc{Isotropic} and \textsc{Anisotropic} runs, with the top row displaying the mean 2D CCF and the bottom row displaying the significance using Equation~\ref{eq:significance}. We find that the two runs still produce visually very similar 2D CCFs and significances: the significance of the pixel marked with a dagger differs by only $0.02\sigma$ between them ($1.78\sigma$ vs.\ $1.80\sigma$).

\begin{figure}[tbp]
    \centering
    \includegraphics[width=0.49\textwidth]{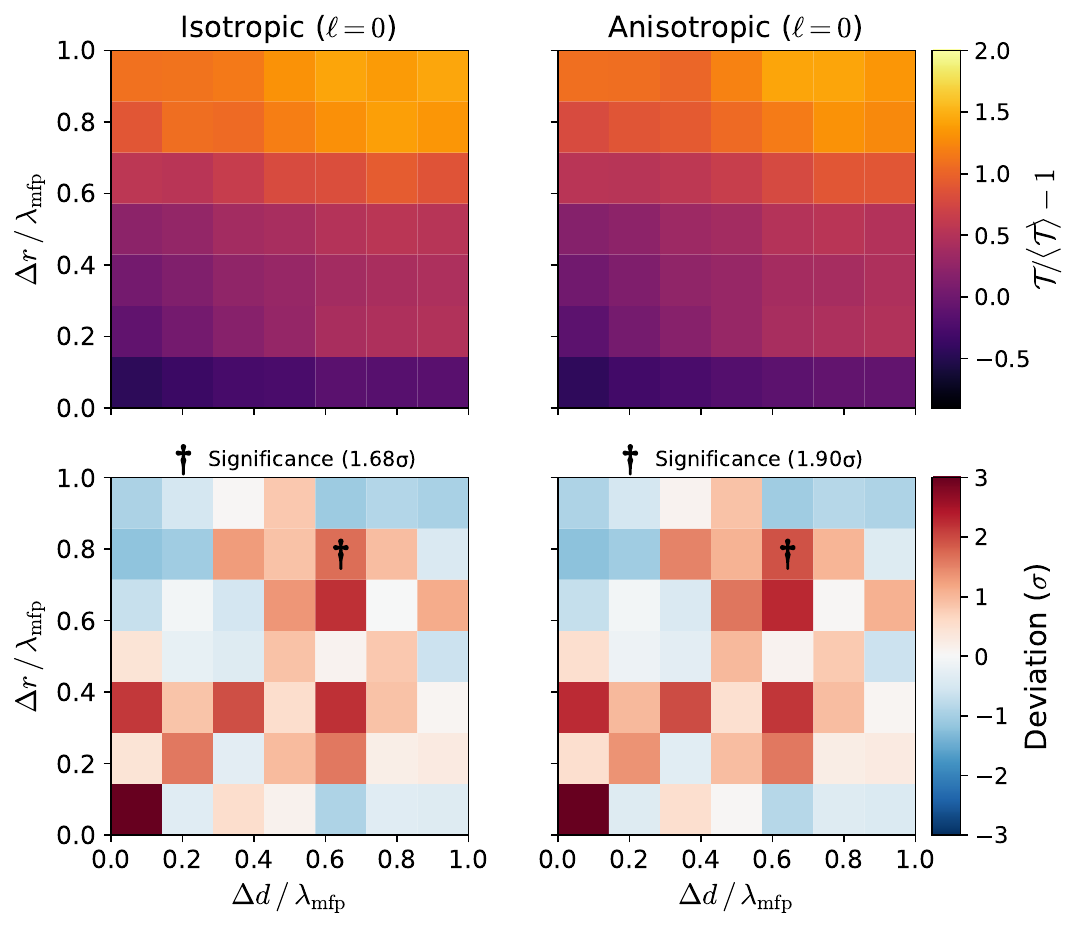}
    \hfill
    \includegraphics[width=0.49\textwidth]{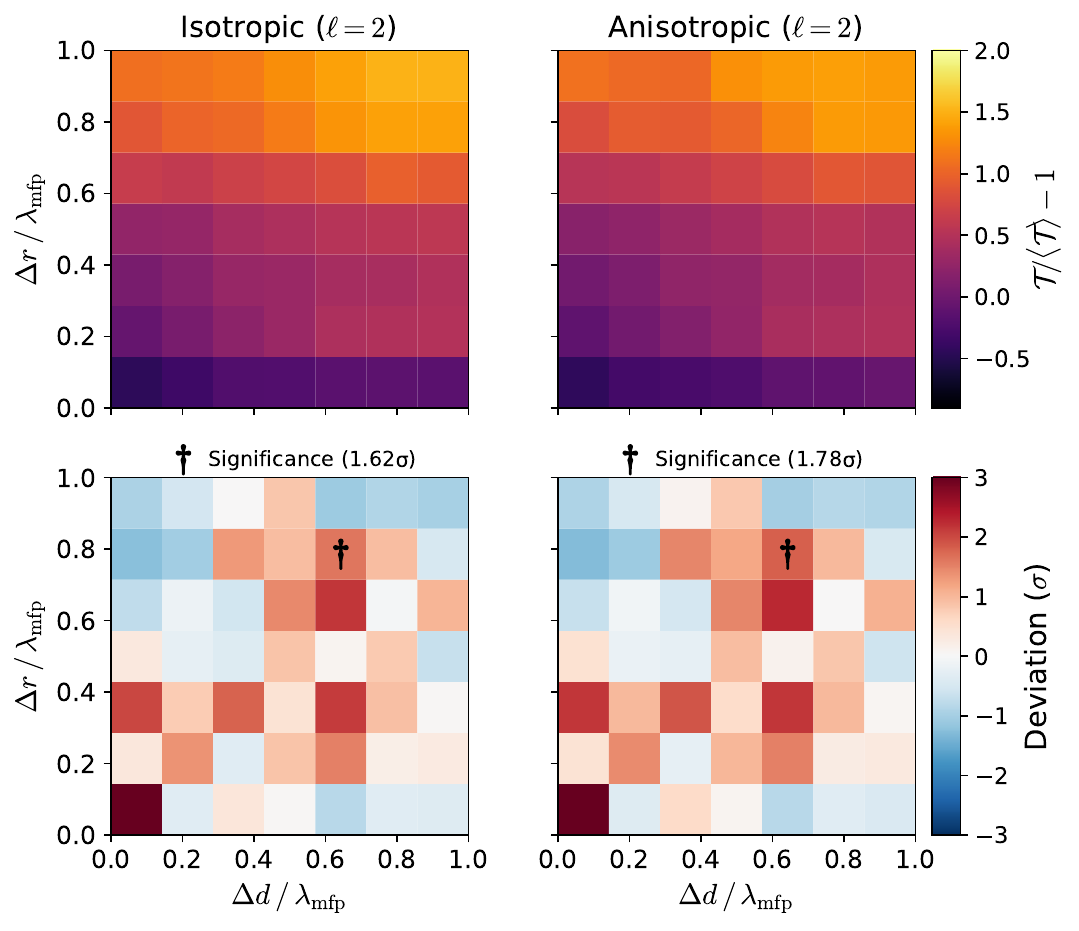}
    \caption{Comparing galaxy--Ly$\alpha$ forest 2D CCFs in our \textsc{Rare Isotropic} and \textsc{Rare Anisotropic} models at \textsc{HealPix} levels $\ell=0$ (left pair of columns) and $\ell=2$ (right pair of columns). We use our \textsc{Lightcone} Method to construct mock sightlines. These 2D CCFs have the same qualitative features as the $\ell=1$ 2D CCFs used in our main results (see Figure~\ref{fig:significance_map_window}). At all levels, the isotropic and anisotropic emission models yield similar 2D CCFs and significance maps.  These results, together with those in Figure \ref{fig:L40_results}, indicate that the similarity of the 2D CCFs in our isotropic and anisotropic source models is likely physical, and not a numerical issue related to RT grid and/or angular resolution, or ray noise.}
    \label{fig:healpix_levels}
\end{figure}

Another concern is that our main results (with \textsc{Healpix} $\ell=1$) could be affected by ray noise or limited angular resolution set by the \textsc{HealPix} level. We tested this using RT simulations in the same box as in our production runs, with $L_{\rm box} = 200~h^{-1}$cMpc.  Our production run uses $\ell=1$ with the maximum number of directions tracked per cell $N_{\rm max} = 48$.  We have performed additional runs with $\ell=0$, $N_{\rm max} = 12$ and $\ell=2$, $N_{\rm max} = 192$.    Raising $\ell$ increases the number of rays emitted from each source cell and raising $N_{\rm max}$ increases the number of rays per cell exempt from merging. Figure~\ref{fig:healpix_levels} compares the 2D CCF from the \textsc{Rare Isotropic} and \textsc{Rare Anisotropic} models across different \textsc{Healpix} and ray-merging levels.  All results shown were constructed using the \textsc{Lightcone} Method.  The results are generally similar at all three $\ell$, $N_{\rm max}$ configurations. 
 Importantly, we do not see major differences in the 2D CCF between the isotropic and anisotropic runs in any configuration.

These results indicate that the similarity of the 2D CCFs in our isotropic and anisotropic source models is likely physical, and not a numerical issue related to RT grid and/or angular resolution, or ray noise.  

\bibliographystyle{JHEP}
\bibliography{references}
\end{document}